\documentclass[12pt]{article}
\usepackage[margin=1.1in]{geometry}
\usepackage{amsmath,amssymb,amsthm}
\usepackage{graphicx}
\usepackage{booktabs}
\usepackage{array}
\usepackage{setspace}
\usepackage{mathtools}
\usepackage{enumitem}
\usepackage{caption}
\usepackage{float}
\usepackage[round]{natbib}
\usepackage{xcolor}
\usepackage[hypertexnames=false,colorlinks=true,linkcolor=blue!50!black,citecolor=blue!50!black,urlcolor=blue!50!black]{hyperref}
\hypersetup{pdftitle={AI and the Labor Bubble: A General Equilibrium Theory of the Rise and Fall of Mass Employment},pdfauthor={Jiawei Chen and Chen Zhang}}

\def\bibrangepair#1,#2\relax{#1-#2}
\newtheorem{theorem}{Theorem}
\newtheorem{proposition}{Proposition}
\newtheorem{lemma}{Lemma}
\newtheorem{corollary}{Corollary}
\newtheorem{assumption}{Assumption}

\newtheorem{definition}{Definition}
\newtheorem{numfinding}{Numerical Finding}

\newcommand{\E}{\mathbb{E}}
\newcommand{\mE}{\mathcal{E}}
\newcommand{\mW}{\mathcal{W}}
\newcommand{\mR}{\mathcal{R}}
\newcommand{\te}{{\theta_e}}
\newcommand{\tw}{{\theta_w}}
\newcommand{\Msf}{\mathsf{M}}
\newcommand{\Psf}{\mathsf{\Pi}}
\newcommand{\tebar}{{\bar\theta_e}}
\newcommand{\twbar}{{\bar\theta_w}}
\newcommand{\cinf}{c_\infty}
\newcommand{\kap}{\kappa}
\newcommand{\bbar}{\bar\beta}

\title{AI and the Labor Bubble:\\A General Equilibrium Theory of the Rise and Fall of Mass Employment\thanks{\fontsize{9}{11}\selectfont\protect\frenchspacing Department of Economics, University of California, Irvine. Chen: jiaweic@uci.edu. \mbox{Zhang: chenz8@uci.edu.}}}
\author{Jiawei Chen \and Chen Zhang}
\date{December 2026}

\newcommand{\CalGammaZero}{0.274}
\newcommand{\CalGammaOne}{0.721}
\newcommand{\CalTau}{0.044}
\newcommand{\CalA}{0.371}
\newcommand{\CalRho}{0.446}
\newcommand{\CalBetaBar}{21.4}
\newcommand{\CalBetaZero}{1.30}
\newcommand{\MuRZ}{0.262}
\newcommand{\MuWZ}{0.295}
\newcommand{\MuEZ}{0.443}
\newcommand{\ShareZ}{0.400}
\newcommand{\WageShareZ}{0.263}
\newcommand{\BetaZ}{1.30}
\newcommand{\OutputZ}{0.161}
\newcommand{\MuRP}{0.334}
\newcommand{\MuWP}{0.548}
\newcommand{\MuEP}{0.117}
\newcommand{\ShareP}{0.824}
\newcommand{\WageShareP}{0.076}
\newcommand{\BetaP}{9.25}
\newcommand{\OutputP}{0.618}
\newcommand{\MuRS}{0.380}
\newcommand{\MuWS}{0.524}
\newcommand{\MuES}{0.096}
\newcommand{\ShareS}{0.845}
\newcommand{\WageShareS}{0.026}
\newcommand{\BetaS}{14.99}
\newcommand{\OutputS}{0.747}
\newcommand{\AlphaP}{0.9147}
\newcommand{\AlphaS}{0.9722}
\newcommand{\SMax}{0.845}
\newcommand{\MuWPpct}{54.8}
\newcommand{\SAtPpct}{82.4}
\newcommand{\CollapseExp}{0.017}
\newcommand{\TermTebar}{0.7199}
\newcommand{\TermMuR}{0.885}
\newcommand{\TermMuE}{0.115}
\newcommand{\TermY}{0.827}
\newcommand{\TermMuRpct}{88.5}
\newcommand{\TermMuEpct}{11.5}
\newcommand{\TauR}{0.979}
\newcommand{\TauT}{0.972}
\newcommand{\TauRUnif}{0.972}
\newcommand{\TauTUnif}{0.954}
\newcommand{\FloorLo}{0.001905}
\newcommand{\FloorHi}{0.002646}
\newcommand{\RiseLhs}{0.721}
\newcommand{\RiseRhs}{0.202}
\newcommand{\EntGenPct}{36.7}
\newcommand{\EntSpecPct}{63.3}
\newcommand{\EntCfWPct}{69.9}
\newcommand{\EntCfRPct}{30.1}
\newcommand{\RhoTabSzero}{0.825}
\newcommand{\RhoTabSone}{0.876}
\newcommand{\RhoTabGapZero}{-0.81}
\newcommand{\RhoTabGapOne}{+1.90}
\newcommand{\RhoRowA}{0.00 & 0.825 & -0.81}
\newcommand{\RhoRowB}{0.25 & 0.836 & -0.27}
\newcommand{\RhoRowC}{0.45 & 0.845 & +0.20}
\newcommand{\RhoRowD}{0.75 & 0.861 & +1.04}
\newcommand{\RhoRowE}{1.00 & 0.876 & +1.90}
\newcommand{\GiniStart}{0.492}
\newcommand{\GiniPeakFull}{0.068}
\newcommand{\GiniTermFull}{0.041}
\newcommand{\GiniPeakMid}{0.677}
\newcommand{\GiniTermMid}{0.693}
\newcommand{\GiniPeakLow}{0.875}
\newcommand{\GiniTermLow}{0.894}
\newcommand{\DynG}{0.033}
\newcommand{\DynTm}{1938}
\newcommand{\DynPeakYear}{2045}
\newcommand{\SensRhoGbar}{0.410}
\newcommand{\SensRhoSelLo}{0.403}
\newcommand{\SensRhoSelHi}{0.529}
\newcommand{\SensEpsStall}{0.832}
\newcommand{\GaussSLo}{0.825}
\newcommand{\GaussSHi}{0.872}
\newcommand{\GaussPearsonHi}{0.94}
\newcommand{\SpanLinAlphaP}{0.9147}
\newcommand{\SpanLinMuWPk}{0.548}
\newcommand{\SpanLinSAtP}{0.824}
\newcommand{\SpanLinMuWZero}{0.295}
\newcommand{\SpanLinSMax}{0.845}
\newcommand{\SpanLinAlphaS}{0.9722}
\newcommand{\SpanAttAlphaP}{0.9685}
\newcommand{\SpanAttMuWPk}{0.444}
\newcommand{\SpanAttSAtP}{0.731}
\newcommand{\SpanAttMuWZero}{0.295}
\newcommand{\SpanAttSMax}{0.772}
\newcommand{\SpanAttAlphaS}{0.9911}
\newcommand{\SpanTaskAlphaP}{0.8943}
\newcommand{\SpanTaskMuWPk}{0.444}
\newcommand{\SpanTaskSAtP}{0.731}
\newcommand{\SpanTaskMuWZero}{0.295}
\newcommand{\SpanTaskSMax}{0.772}
\newcommand{\SpanTaskAlphaS}{0.9686}
\newcommand{\SpanBiasAlphaP}{0.9392}
\newcommand{\SpanBiasMuWPk}{0.373}
\newcommand{\SpanBiasSAtP}{0.663}
\newcommand{\SpanBiasMuWZero}{0.295}
\newcommand{\SpanBiasSMax}{0.714}
\newcommand{\SpanBiasAlphaS}{0.9822}
\newcommand{\SpanAttSelgap}{0.07}
\newcommand{\SpanAttWf}{0.527}
\newcommand{\RecalGammaZero}{0.239}
\newcommand{\RecalTau}{0.0047}
\newcommand{\RecalA}{0.253}
\newcommand{\RecalRho}{0.362}
\newcommand{\RecalAlphaS}{0.9955}
\newcommand{\HoldGammaZero}{0.262}
\newcommand{\HoldA}{0.286}
\newcommand{\HoldRho}{0.460}
\newcommand{\HoldTau}{0.04}
\newcommand{\HoldAlphaP}{0.9106}
\newcommand{\HoldSAtP}{0.837}
\newcommand{\HoldSMax}{0.862}
\newcommand{\HoldAlphaS}{0.9743}
\newcommand{\HoldMuWPk}{0.519}

\begin{document}
\lefthyphenmin=2\righthyphenmin=3
\maketitle

\begin{abstract}\setstretch{1.10}
\noindent Advances in artificial intelligence have raised concerns that machines could displace large numbers of workers. We develop a general equilibrium model that explains how automation might first expand wage employment and eventually eliminate it. Automation leaves fewer tasks for employees but can also help entrepreneurs oversee more production. As more productive firms expand, some proprietors can earn more working for someone else. When automation is nearly complete, however, even large firms need few employees. We call the resulting rise and fall in the population share of wage earners the \emph{labor bubble}, which captures the idea that mass wage employment may be a historically contingent feature of market economies. We prove that if the wage share of output has a nonnegative initial slope, wage employment initially rises and peaks later than the wage share. This holds for every correlation between entrepreneurial and worker ability in our baseline model. In our calibration, the wage share peaks when about $31$ percent of tasks are automated. The fraction of the population earning wages continues to rise until about $91.5$ percent are automated. In our simulations, moving from no automation to near-full automation lowers income inequality under equal capital ownership and raises it under concentrated ownership. At full automation, taxes on entrepreneurial profits finance transfers to nonparticipants. The tax rate that maximizes the transfer per recipient is lower than the revenue-maximizing rate because higher taxes increase the number of recipients.
\end{abstract}

\vspace{0.75em}
{\small\setstretch{1.0}\noindent\textbf{Keywords:} artificial intelligence, automation, mass employment, occupational choice, span of control, entrepreneurship, redistribution.\\[0.6em]
\textbf{JEL codes:} E24, H21, J23, J24, L26, O33.\par}

\vspace*{0.9em}
\newpage

\section{Introduction}\label{sec:intro}

For much of U.S. history, technological progress went hand in hand with a shift from self-employment to wage work \citep{Lebergott1964}. By 2015, only $10.1$ percent of employed Americans were self-employed, even counting owners of incorporated businesses \citep{Hipple2016}. Could the same forces that helped make wage employment so widespread eventually bring it to an end?

Advances in artificial intelligence (AI) raise the prospect that firms could automate most of the tasks for which they now hire workers. What would happen to employment and wages? Who would buy the goods that firms produced, and how could a government finance transfers if few people earned wages?

We study two ways in which automation changes the demand for employees. First, automation reduces the share of production tasks performed by employees. Second, automation can extend an entrepreneur's span of control. For example, when software handles scheduling, monitoring, or recordkeeping, one person can oversee more production. In our calibration, the expansion of managerial span initially outweighs task displacement. As more productive entrepreneurs expand their firms, some proprietors find it more profitable to work for a wage. Eventually, task displacement dominates. When nearly all production tasks are automated, even large firms need few employees. We call the resulting rise and fall in the population share of wage earners the \emph{labor bubble}, which captures the idea that mass wage employment may be a historically contingent feature of market economies.\footnote{For a related argument about why firms might eventually dispense with hired labor, see Daniel Miessler, \href{https://danielmiessler.com/blog/the-real-bubble-is-human-labor}{\emph{The Bubble Is Labor}} (December 8, 2025).}

We trace this path through a sequence of static equilibria indexed by the fraction $\alpha$ of production tasks that are automated. Each person has two abilities, one for running a firm and one for working as an employee. Entrepreneurs produce differentiated goods under monopolistic competition. Together with their employees, they make up the workforce. People who choose neither occupation receive a transfer financed by taxes on wages and profits. All three groups can own capital. Because consumers value variety, entrepreneurs continue to buy one another's goods even when wage income vanishes. After-tax profits, capital income, and transfers finance consumption.

Our first result gives a sufficient condition for a labor bubble. If the wage share of output has a nonnegative initial slope, wage employment initially rises as a share of both the population and the workforce. This holds for every ability correlation and tax rate in our baseline model. With a linear span of control, both employment shares peak strictly after the wage share of output under this condition. Even when the condition fails, both employment shares converge to zero as automation approaches completion. Transfers affect how quickly employment falls. With a positive tax rate, the transfer gives employees an alternative to accepting a low wage. Without transfers, many people may continue to work for very low pay until automation is nearly complete.

Second, the correlation between the two abilities affects both the peak employee share of the workforce and the selection of entrepreneurs. Under perfect alignment, the most productive entrepreneurs would also make the most productive employees. Under independence, some people run firms in part because they would earn little as employees. At otherwise identical baseline parameters, the difference in mean worker ability between entrepreneurs and employees is $+1.90$ standard deviations under alignment and $-0.81$ under independence, each evaluated at the corresponding peak employee share of the workforce.

We use survey evidence from \citet{LevineRubinstein2017} on the early characteristics of incorporated business owners and salaried workers to motivate a benchmark gap of $+0.20$ standard deviations. We calibrate the model to match this gap and three occupational shares. By construction, the employee share of the workforce starts at $40$ percent and peaks at $84.5$ percent. At that peak, we match the ability gap and a participation rate of $62$ percent. Together, these four targets imply a correlation of $0.45$ between entrepreneurial and worker ability.

In an alternative calibration, we drop the peak-share target, fix the tax rate at $4$ percent, and match the ability gap and participation rate when wage employment peaks as a share of the population. Employees then account for $83.7$ percent of the workforce at that point and $86.2$ percent at their highest share.

Third, the correlation between abilities ceases to matter for output and occupational shares in the post-labor economy. Once production requires no employees, the decision to run a firm depends on entrepreneurial ability alone. For given technology, demand, and distribution of entrepreneurial ability, the tax rate determines the division of the population between entrepreneurs and transfer recipients. As wage employment vanishes, the wage per efficiency unit of labor converges to a positive value with transfers and to zero without them.

At full automation, taxes on entrepreneurial profits finance the entire transfer program. We derive closed-form expressions for the tax rates that maximize revenue and the transfer per recipient. The latter rate is always lower. As taxes rise, some entrepreneurs opt to receive transfers instead of running firms. Just above the transfer-maximizing rate, a tax increase raises revenue, but the number of recipients grows faster in percentage terms.

\begingroup
\clubpenalty=10000
Finally, who owns capital matters for inequality even when it has no effect on occupational choice. In our calibration, the Gini coefficient of after-tax income is $0.49$ without automation. Near full automation it is $0.04$ under equal ownership and $0.89$ if all capital is split equally among a randomly selected $10$ percent of the population.\par
\endgroup

As capital's share of output grows, the Gini coefficients in these two economies diverge well before wage employment peaks. In our baseline calibration, the wage share of output peaks when about $31$ percent of tasks are automated. The population share earning wages rises gradually until about $91.5$ percent are automated and then falls sharply.

These findings have implications for how we assess the effects of AI. A declining wage share of output need not signal an impending decline in wage employment. Indeed, wage employment can continue to expand even as average earnings per employee fall sharply relative to output per person. The distribution of capital ownership also matters. Two economies can experience identical changes in employment, wages, and output yet see income inequality move in opposite directions.

\subsection*{Related literature}

Our analysis builds on models in which capital replaces labor in particular tasks \citep{Zeira1998,AcemogluRestrepo2018,AcemogluRestrepo2019}. New tasks can restore the demand for labor in the framework of \citet{AcemogluRestrepo2018,AcemogluRestrepo2019}. \citet{AcemogluAutor2011} and \citet{Autor2015} review the task approach, and \citet{AutorChinSalomonsSeegmiller2024} document the emergence of new work in the United States. We study a different source of employment growth. Even with a fixed set of production tasks, automation can induce entrepreneurs to expand their firms and other proprietors to become employees.

The expansion of firms draws on the literature on span of control and the organization of production. Managerial talent limits firm size in \citet{Lucas1978}, and hierarchical control magnifies the returns to talent in \citet{Rosen1982}. \citet{Garicano2000} and \citet{GaricanoRossiHansberg2006} study how firms organize knowledge and communication. \citet{Gennaioli2013} examine the contributions of worker and entrepreneurial human capital to regional development. Our model links changes in span of control and the replacement of labor in production to the same measure of automation.

\citet{Bessen2019} explains the rise and fall of employment in individual industries through changes in the elasticity of demand. \citet{IdeTalamas2025} study how AI reallocates work in knowledge hierarchies. We ask how changes in managerial span and task demand together affect the economy-wide division of the population among proprietors, employees and nonparticipants.

Our treatment of occupational choice follows the Roy model of selection \citep{Roy1951,HeckmanHonore1990}. \citet{Lazear2005} emphasizes the breadth of skills required for entrepreneurship. \citet{LevineRubinstein2017} document differences in selection between incorporated and unincorporated business owners, and \citet{HurstPugsley2011} show that many small business owners have little intention of innovating or expanding. We allow the returns to working for someone else and running one's own business to depend on different abilities. The correlation between them determines how informative a person's prospects in one occupation are about prospects in the other. We abstract from learning and firm dynamics, which are central to studies of industry evolution \citep{Jovanovic1982,Hopenhayn1992}.

The post-labor analysis draws on work on AI, growth, and the demand for expertise \citep{KorinekStiglitz2019,AghionJonesJones2019,Nordhaus2021,AutorThompson2025}. \citet{HemousOlsen2022} and \citet{Moll2022} study the distributional consequences of automation. We hold capital ownership fixed within each scenario to isolate its effect on the distribution of income. Research on the taxation and regulation of automation studies the incentives to adopt labor-saving technologies \citep{GuerreiroRebeloTeles2022,Thuemmel2023,CostinotWerning2023}. We take adoption as given and ask how much revenue a tax on wages and profits can raise when wage income disappears.

Measurement also matters for the comparison with historical data. \citet{Gollin2008} studies how self-employment varies with economic development. \citet{Hipple2016} count incorporated business owners as self-employed, whereas the OECD classifies people working in corporate enterprises as employees \citep{OECDSelfEmployment}. We use stylized calibration targets and explain how they relate to these measures in Section~\ref{sec:quantitative}.

Sections~\ref{sec:model} and \ref{sec:equilibrium} present the model and characterize equilibrium. Section~\ref{sec:bubble} establishes conditions for a labor bubble. Section~\ref{sec:correlation} studies how the correlation between abilities affects peak employment and entrepreneurial selection. Sections~\ref{sec:postlabor} and \ref{sec:distribution} examine the post-labor economy and income inequality. Section~\ref{sec:quantitative} presents the calibration, Section~\ref{sec:discussion} discusses extensions, and Section~\ref{sec:conclusion} concludes.

\section{The Model}\label{sec:model}

\subsection{Environment}

We solve a static economy at each level of automation. Section~\ref{sec:calendar} illustrates one way to map these equilibria into calendar time. A unit mass of agents has abilities $(\te,\tw)\in[0,1]^2$. Entrepreneurial ability $\te$ determines a firm's total factor productivity. Worker ability $\tw$ determines the efficiency units of labor an employee supplies. Each ability has marginal distribution $F(\theta)=\theta^a$, $a>0$. When $a=1$, ability is uniform. When $a<1$, fewer agents have ability above any given interior threshold than under the uniform distribution.

This one-parameter family allows the mass of highly productive agents to vary while preserving closed-form solutions for the two extreme correlations, the terminal allocation, and the fiscal optima. Appendix~\ref{app:calibration} reports how the calibration moments respond to $a$.

The abilities are perfectly aligned for a fraction $\rho\in[0,1]$ of agents, whom we call \emph{generalists}. Each draws a single $\theta\sim F$ and has $\te=\tw=\theta$. The remaining agents, whom we call \emph{specialists}, draw the two abilities independently from $F$. The resulting copula is
\begin{equation}\label{eq:copula}
C_\rho(u,v) \;=\; \rho\,\Msf(u,v) \;+\; (1-\rho)\,\Psf(u,v),
\qquad \Msf(u,v) = \min(u,v),\quad \Psf(u,v) = uv,
\end{equation}
where $\Msf$ and $\Psf$ are the comonotone and independence copulas. For any common continuous marginal with finite, positive variance, the Pearson and Spearman correlations of the two abilities both equal $\rho$ (Appendix~\ref{app:proofs}). We write $dF_\rho$ for the probability measure with joint distribution $F_\rho(x,y)=C_\rho(F(x),F(y))$.

A correlation coefficient alone leaves the joint distribution unspecified. The mixture gives $\rho$ a direct interpretation and simplifies computation. At given cutoffs, each occupational share and aggregate is a weighted average of two closed-form expressions. Section~\ref{sec:quantitative} checks how the results change under a Gaussian copula with the same marginals. In that case, the correlation of the underlying normal draws generally differs from the Pearson correlation of the abilities.

Our terminology describes how abilities are drawn. A generalist's ability carries over fully from one occupation to the other, a particular way to model the breadth of skills emphasized by \citet{Lazear2005}. A specialist may draw high ability in both occupations or in neither. Section~\ref{sec:necessity} asks a separate question about the alternatives available to entrepreneurs.

Each agent chooses one occupation. Entrepreneurs ($\mE$) produce differentiated varieties, employees ($\mW$) supply $\tw$ efficiency units of labor at wage $w$ per unit, and recipients ($\mR$) do neither and receive a public transfer $T$. We denote the respective population shares by $\mu_E$, $\mu_W$, and $\mu_R$.

\subsection{Preferences and demand}

All agents have the same constant-elasticity-of-substitution (CES) preferences over the varieties supplied by active firms \citep{DixitStiglitz1977}. They spend their entire income on the CES composite, whose price we normalize to one. With elasticity of substitution $\varepsilon>1$, aggregate consumption equals output $Y=(\int_{\mE} y(\te)^\zeta\,dF_\rho)^{1/\zeta}$, and a firm selling $y(\te)$ units earns revenue
\begin{equation}
R(\te) \;=\; Y^{1/\varepsilon}\, y(\te)^{\zeta}, \qquad \zeta \equiv \frac{\varepsilon-1}{\varepsilon} \in (0,1).
\end{equation}
Each firm takes aggregate output as given, so the elasticity of its revenue with respect to its own output is $\zeta$. Marginal revenue is therefore $\zeta$ times the price. At the firm's optimum, marginal revenue equals marginal cost, giving a Lerner index of $1-\zeta=1/\varepsilon$.

These preferences exhibit a love of variety. For a given total quantity of goods, consumers are better off when that quantity is spread evenly across more varieties. Aggregate output thus depends on both the scale of individual firms and the number of varieties. Even when wage income vanishes, entrepreneurs continue to buy one another's products, and capital owners spend their rental income. When the tax rate is positive, taxes on entrepreneurial profits finance purchases by transfer recipients.

\subsection{Technology and automation}\label{sec:technology}

An active entrepreneur of ability $\te$ produces with capital $k$ and efficiency labor $\ell$ according to
\begin{equation}\label{eq:production}
y(\te) \;=\; \te \, k^{\alpha\gamma(\alpha)} \, \ell^{(1-\alpha)\gamma(\alpha)},
\end{equation}
where $\alpha\in[0,1]$ is the share of automated tasks. It determines the relative weights on capital and labor. The span of control $\gamma(\alpha)$ measures returns to scale in these two inputs. Combining technology and demand gives the revenue elasticities
\begin{equation}\label{eq:elasticities}
e_k(\alpha) = \zeta\,\alpha\,\gamma(\alpha), \qquad
e_\ell(\alpha) = \zeta\,(1-\alpha)\,\gamma(\alpha), \qquad
\eta(\alpha) \equiv e_k + e_\ell = \zeta\,\gamma(\alpha).
\end{equation}

We assume that span of control increases linearly with automation or remains constant,
\begin{equation}\label{eq:gammalinear}
\gamma(\alpha) \;=\; \gamma_0 + \gamma_1\,\alpha.
\end{equation}
One interpretation of this specification is that firms gradually adopt practices that allow a given entrepreneur to manage production on a larger scale.

\begin{lemma}[Modular organizational foundation]\label{lem:modular}
Let the firm consist of a unit continuum of complementary organizational modules acting on the common variable-input composite $X = k^{\alpha}\ell^{1-\alpha}$. A share $m(\alpha)$ of modules operates under a high-scalability protocol with elasticity $\gamma_H$ and the rest under a traditional protocol with elasticity $\gamma_L < \gamma_H$, and modules aggregate geometrically according to $\log(y/\te) = [1-m(\alpha)]\,\gamma_L \log X + m(\alpha)\,\gamma_H \log X$. Then $y = \te\, X^{\gamma_m(\alpha)}$ with $\gamma_m(\alpha) = \gamma_L + (\gamma_H - \gamma_L)\, m(\alpha)$. If protocol adoption moves one-for-one with task automation, $m(\alpha) = \alpha$, this is exactly \eqref{eq:production} with the linear span \eqref{eq:gammalinear}, $\gamma_0 = \gamma_L$ and $\gamma_1 = \gamma_H - \gamma_L$.
\end{lemma}

Because each protocol applies to the same composite $X$, the change in protocol raises both input elasticities at a fixed interior task mix. The assumption $m(\alpha)=\alpha$ says that the adoption of new organizational practices keeps pace with task automation. Appendix~\ref{sec:foundations} examines what happens when the two proceed at different rates. The initial employment results depend on the level and slope of span at zero. The analysis of the entire path, including Lemma~\ref{lem:omega}, uses additional restrictions on its shape.

\begin{assumption}\label{ass:parameters}
The parameters satisfy
\[
\text{(i) } \gamma_0 > 0; \qquad
\text{(ii) } \gamma_1 \geq 0; \qquad
\text{(iii) } \zeta\,(\gamma_0 + \gamma_1) < 1; \qquad
\text{(iv) } \varepsilon > 1 + 1/\gamma_0.
\]
\end{assumption}

Conditions (i) and (ii) make span positive and nondecreasing. Condition (iii) keeps $\eta(\alpha)<1$ through full automation. Firm revenue is then strictly concave in the inputs used at positive quantities, and the optimal scale is finite at positive prices for those inputs. Condition (iv) guarantees that the profit elasticity
\begin{equation}
\beta(\alpha) \;\equiv\; \frac{\zeta}{1-\eta(\alpha)}
\end{equation}
exceeds one at $\alpha=0$ and hence throughout the path. This makes operating profit strictly convex in entrepreneurial ability. Conditions (iii) and (iv) are independent. The former bounds $\eta(1)$ from above and the latter bounds $\eta(0)$ from below.

The elasticity $\beta$ measures how much operating profit changes with entrepreneurial ability. It increases with $\eta$ and is therefore strictly increasing in $\alpha$ if $\gamma_1>0$. We write $\bar\eta=\zeta(\gamma_0+\gamma_1)$ and $\bbar=\zeta/(1-\bar\eta)$ for the terminal elasticities.

\subsection{Government}\label{sec:government}

The government taxes wages and entrepreneurial profits at a common rate $\tau\in[0,1)$ and pays a transfer $T$ to each nonparticipant. Capital income is untaxed.\footnote{A tax on income from exogenous capital holdings would still leave after-tax capital income common to all three occupational payoffs. The additional tax revenue would affect occupational choices through the transfer budget.} The government balances its budget,
\begin{equation}\label{eq:budget}
T \cdot \mu_R \;=\; \tau \big( w L + \Pi \big),
\end{equation}
where $L$ is aggregate efficiency labor, $wL$ the wage bill, and $\Pi$ aggregate operating profit. The transfer provides an alternative to both wage work and entrepreneurship. This feature will determine the limiting wage. A universal payment would enter all three payoffs equally. Since agents place no separate value on leisure, almost everyone would then choose an active occupation for $\alpha<1$.

\subsection{Occupational choice and capital ownership}\label{sec:occchoice}

Capital is in fixed aggregate supply $K = 1$ and is owned by agents. Each agent $i$ holds an exogenous endowment $\kappa_i \geq 0$ of capital with $\int \kappa_i \, di = 1$, and the ownership distribution is statistically independent of the ability pair $(\te,\tw)$. Given prices, an agent of type $(\te,\tw)$ with capital $\kappa_i$ compares the after-tax incomes
\begin{equation}\label{eq:payoffs}
\underbrace{(1-\tau)\,\pi(\te) + r\kappa_i}_{\text{entrepreneur}}, \qquad
\underbrace{(1-\tau)\, w\, \tw + r\kappa_i}_{\text{employee}}, \qquad
\underbrace{T + r\kappa_i}_{\text{recipient}},
\end{equation}
where $r$ is the capital rental rate and $\pi(\te)$ is the operating profit of a firm run by ability $\te$, net of factor payments and gross of the income tax.

\begin{lemma}[Ownership neutrality]\label{lem:ownership}
Because $r\kappa_i$ enters the three payoffs in \eqref{eq:payoffs} identically, the occupational allocation, all cutoffs, prices, and aggregates are invariant to the ownership distribution. Independence from ability simplifies the distributional exercise but is unnecessary for this cancellation. Ownership affects only the personal distribution of income, which Section~\ref{sec:distribution} studies.
\end{lemma}

What matters is that each person keeps the same capital income in all three occupations. For example, if running a firm conferred a right to capital income, that income would enter the decision to become an entrepreneur.

After canceling capital income, entrepreneurial earnings depend on $\te$ alone and wage earnings on $\tw$ alone. We use this fact to characterize the boundaries between occupations.

\section{Equilibrium}\label{sec:equilibrium}

\subsection{Firm behavior and factor payments}

An entrepreneur of ability $\te$ chooses $k$ and $\ell$ to maximize revenue net of factor costs. With the constant elasticities \eqref{eq:elasticities}, optimal factor spending is a fixed share of revenue, $rk = e_k R$ and $w\ell = e_\ell R$, and maximized operating profit is
\begin{equation}\label{eq:profit}
\pi(\te) \;=\; (1-\eta)\,\Lambda\,\te^{\beta}, \qquad \beta = \frac{\zeta}{1-\eta},
\end{equation}
where $\Lambda$ depends on aggregate output and efficiency labor according to
\begin{equation}\label{eq:lambda}
\Lambda \;=\; Y^{1-\beta} L^{\,e_\ell \sigma}, \qquad \sigma \equiv \frac{1}{1-\eta},
\end{equation}
and aggregation over active firms delivers
\begin{equation}\label{eq:aggY}
Y^{\beta} \;=\; L^{\,e_\ell \sigma}\, S, \qquad
S \;\equiv\; \int_{\mE} \te^{\beta}\, dF_\rho, \qquad
w \;=\; \frac{e_\ell\, Y}{L}, \qquad rK = e_k\,Y.
\end{equation}
The wage bill and capital income are thus $e_\ell Y$ and $e_k Y$. Aggregate operating profit is $\Pi=(1-\eta)Y$, so taxable income is $wL+\Pi=(1-\eta+e_\ell)Y\equiv AY$.

\subsection{The geometry of occupational choice}

\begin{figure}[t]
\centering
\includegraphics[width=0.52\textwidth]{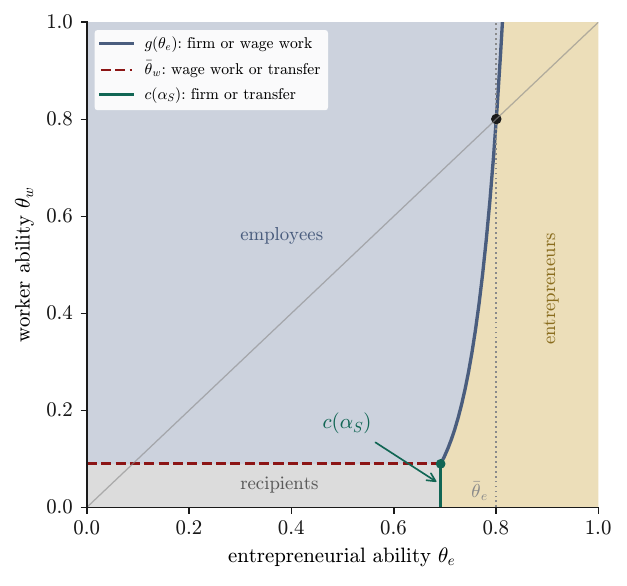}
\caption{Occupational choice at the calibrated composition peak $\alpha_S$. The solid blue curve separates employees from entrepreneurs. The horizontal segment at $\twbar$ separates employees from recipients. The vertical segment at $c(\alpha_S)$ separates entrepreneurs from recipients. The black dot marks the diagonal crossing at $(\tebar,\tebar)$. The shaded regions represent choices, and their probabilities depend on both the marginals and the copula.}
\label{fig:anatomy}
\end{figure}

By Lemma~\ref{lem:ownership} capital income cancels from occupational comparisons, so choices depend on $(1-\tau)\pi(\te)$, $(1-\tau)w\tw$, and $T$. Define the cutoffs
\begin{equation}\label{eq:cutoffs}
(1-\tau)\,\pi(\tebar) \;=\; (1-\tau)\, w\, \tebar
\quad\text{and}\quad
(1-\tau)\, w\, \twbar \;=\; T .
\end{equation}
The positive solution $\tebar$ of the first equation is the crossing of entrepreneurial and employee earnings on the diagonal, extrapolated if it lies above one. The second equation defines the participation cutoff. From \eqref{eq:profit}, the boundary between entrepreneurship and wage work is
\begin{equation}\label{eq:gboundary}
g(\te) \;=\; \frac{(1-\tau)\pi(\te)}{(1-\tau)w} \;=\; \tebar^{\,1-\beta}\, \te^{\beta},
\end{equation}
so that an agent is an entrepreneur if $g(\te)\geq\max(\tw,\twbar)$, an employee if $\tw>g(\te)$ and $\tw\geq\twbar$, and a recipient otherwise. The convex boundary $g$ crosses the diagonal from below at $\tebar$. A different threshold determines when entrepreneurship pays as much as the transfer. Write
\[
 c(\alpha)\equiv g^{-1}(\twbar)
       =\big(\tebar^{\,\beta-1}\twbar\big)^{1/\beta}.
\]
An agent with $\te<c(\alpha)$ cannot profitably enter, even if the alternative is nonparticipation. This distinction matters near full automation. Figure~\ref{fig:anatomy} displays the calibrated geometry at the composition peak $\alpha_S$.

Integrating over the three regions gives the occupational shares, $L$, and $S$. The generalist component requires integration along the diagonal and the specialist component over the unit square. Both yield closed forms (Appendix~\ref{app:equilibrium}). Substituting \eqref{eq:lambda} and \eqref{eq:aggY} into the diagonal earnings condition gives
\begin{equation}\label{eq:E1}
(1-\eta)\, L\, \tebar^{\,\beta-1} \;=\; e_\ell\, S,
\tag{E1}
\end{equation}
and the government budget, after substituting $T = (1-\tau)w\twbar$ and $w = e_\ell Y/L$, reads
\begin{equation}\label{eq:E2}
(1-\tau)\, e_\ell\, \twbar\, \mu_R \;=\; \tau\, A\, L .
\tag{E2}
\end{equation}

We focus on positive-output equilibria. For $\alpha<1$, an equilibrium consists of cutoffs satisfying \eqref{eq:E1} and \eqref{eq:E2}, the implied occupational choices and demand for inputs in productive use, and prices, output and the transfer given by \eqref{eq:aggY} and \eqref{eq:cutoffs}. At $\alpha=0$, capital is unused and $r=0$. At $\alpha=1$, Section~\ref{sec:postlabor} characterizes the allocation directly.

\subsection{Existence, uniqueness, and the two extremes}

\begin{proposition}[Equilibrium]\label{prop:equilibrium}
Fix $a>0$, $\rho\in[0,1]$, $\tau\in[0,1)$ and parameters satisfying Assumption~\ref{ass:parameters}. Consider equilibria with positive output.
\begin{itemize}[itemsep=1pt]
\item[(i)] For each $\alpha\in[0,1)$ and every $\twbar\in[0,1)$, \eqref{eq:E1} has exactly one positive solution $\tebar(\twbar)$. The residual $(1-\eta)L\tebar^{\beta-1}-e_\ell S$ is continuous and nondecreasing in $\tebar$, strictly increasing wherever $L>0$, negative near zero and positive for large $\tebar$.
\item[(ii)] For each $\alpha\in[0,1)$ the equilibrium cutoffs are unique. The cutoffs, occupational shares, factor prices and output vary continuously with $\alpha$ on this interval. At $\tau=0$ the participation cutoff is zero.
\item[(iii)] In the two extreme cases $\rho = 1$ and $\rho = 0$ the equilibrium is unique and available in closed form (Propositions~\ref{prop:pole1} and \ref{prop:pole0}).
\end{itemize}

\end{proposition}

For computation we solve \eqref{eq:E1} at a given participation cutoff, then search for the cutoff that balances the government budget. For $0<\rho<1$ and $\tau>0$, we reverse this order in the uniqueness proof. At any given diagonal crossing, raising the participation cutoff increases the transfer bill relative to the tax base. The budget therefore fixes a single participation cutoff. Appendix~\ref{app:equilibrium} shows that along this budget curve a rescaled entry residual crosses zero exactly once, even if the diagonal crossing exceeds one.

The two extreme correlations yield explicit solutions that we use to interpret the employment response and to check our numerical procedure.

\begin{proposition}[Aligned abilities]\label{prop:pole1}
For $\alpha<1$, let $\rho = 1$ and define $\omega \equiv e_\ell/(1-\eta)$ and
\begin{equation}\label{eq:kappa_a}
\kap_a \;\equiv\; \frac{\tau a A + (a+1)(1-\tau)\, e_\ell}{(1-\tau)(1-\eta)}
\;=\; \frac{\tau a}{1-\tau} \;+\; \frac{\tau a + (a+1)(1-\tau)}{1-\tau}\;\omega .
\end{equation}
Then the equilibrium cutoffs are
\begin{equation}\label{eq:pole1}
\tebar^{\,\beta+a} \;=\; \frac{\kap_a}{\beta + a + \kap_a}, \qquad
\varphi^{\,a+1} \;\equiv\; \left(\frac{\twbar}{\tebar}\right)^{a+1}
\;=\; \frac{\tau a A}{\tau a A + (a+1)(1-\tau)\, e_\ell},
\end{equation}
and the occupational masses are $\mu_E = 1 - \tebar^{\,a}$, $\mu_W = \tebar^{\,a}(1 - \varphi^{\,a})$, $\mu_R = \twbar^{\,a}$. The ratio $\varphi$ depends on $(\alpha,\tau)$ only through $(\omega,\tau)$ and is strictly decreasing in $\omega$ when $\tau > 0$. The coefficient $\kap_a$ is affine and strictly increasing in $\omega$.
\end{proposition}

\begin{proposition}[Independent abilities]\label{prop:pole0}
For $\alpha<1$, let $\rho=0$, $p=1+a+a/\beta$ and $\tau\in[0,1)$. If $e_\ell\leq\zeta$, then $\tebar\leq1$ and
\begin{equation}\label{eq:pole0}
\twbar^{\,p} \;=\; \frac{\tau a A}{\tau a A + p\,(1-\tau)\, e_\ell},
\end{equation}
with $\tebar$ given in Appendix~\ref{app:equilibrium}. If $e_\ell>\zeta$, then $\tebar>1$. In this case let $v=g(1)=\tebar^{\,1-\beta}$ and $z=\twbar/v$. The cutoffs are given by
\[
 z^p=\frac{\tau a A}{\tau a A+p(1-\tau)\zeta},\qquad
 v^{a+1}=\left[1+\frac{a+1}{p}\left(\frac{e_\ell}{\zeta}-1\right)(1-z^p)\right]^{-1},
\]
with $\twbar=vz$ and $\tebar=v^{-1/(\beta-1)}$. Both cases give $\twbar=0$ at $\tau=0$. Only the first case arises in our calibrations.
\end{proposition}

For $0<\rho<1$, we evaluate the two components at common cutoffs and solve \eqref{eq:E1} and \eqref{eq:E2} by nested root searches. We check the solver against the closed forms at $\rho=0$ and $\rho=1$ and against direct occupational choices on a fine grid of abilities.

\section{The Labor Bubble}\label{sec:bubble}

We first distinguish the two measures of wage employment. We then show why wage employment eventually disappears and derive conditions under which it initially rises.

\subsection{Two measures of wage employment}\label{sec:objects}

The \emph{population employee share} $\mu_W(\alpha)$ is the fraction of the population earning a wage. The \emph{employee share of the workforce} is
\begin{equation}\label{eq:sdef}
s(\alpha) \;\equiv\; \frac{\mu_W(\alpha)}{\mu_W(\alpha) + \mu_E(\alpha)},
\end{equation}
the fraction of active workers who are employees. Its denominator includes proprietors and excludes transfer recipients. We define the two peak automation levels by
\begin{equation}\label{eq:peaks}
\alpha_P \equiv \min\operatorname*{arg\,max}_{\alpha}\,\mu_W(\alpha),\qquad
\alpha_S \equiv \min\operatorname*{arg\,max}_{\alpha}\,s(\alpha).
\end{equation}
We take the earliest maximizer in case of ties. At $\tau=0$, everyone participates, so the shares and their maximizers coincide. In the baseline calibration, participation falls fast enough after $\alpha_P$ for $s$ to keep rising even as $\mu_W$ falls. Table~\ref{tab:path} reports both peaks.

\begin{definition}[Labor bubble]\label{def:bubble}
The economy exhibits a \emph{labor bubble} if the population employee share $\mu_W$ exceeds $\mu_W(0)$ for all sufficiently small $\alpha>0$, attains an interior maximum, and converges to zero as $\alpha\to1$. The definition allows multiple local maxima and imposes no ordering on $\alpha_P$ and $\alpha_S$.
\end{definition}

\subsection{The labor demand index}

The ratio of the wage bill to aggregate operating profit gives a useful index of labor demand,
\begin{equation}
\omega(\alpha) \;\equiv\; \frac{e_\ell(\alpha)}{1-\eta(\alpha)}.
\end{equation}
Under the linear specification \eqref{eq:gammalinear}, the sign of a quadratic determines how $\omega$ changes with automation.

\begin{lemma}[Shape of $\omega$ under linear span]\label{lem:omega}
Let $\gamma(\alpha) = \gamma_0 + \gamma_1\alpha$ under Assumption~\ref{ass:parameters} and define
\begin{equation}\label{eq:Dquad}
D(\alpha) \;\equiv\; \zeta\gamma_1^2\,\alpha^2 \;-\; 2\gamma_1(1-\zeta\gamma_0)\,\alpha \;+\; \big(\gamma_1-\gamma_0+\zeta\gamma_0^2\big),
\end{equation}
an upward parabola for $\gamma_1>0$ (a negative constant otherwise) with $\mathrm{sign}\,\omega'(\alpha) = \mathrm{sign}\,D(\alpha)$ and $D(1) = (\gamma_0{+}\gamma_1)\big(\zeta(\gamma_0{+}\gamma_1)-1\big) < 0$.
\begin{itemize}[itemsep=1pt]
\item[(i)] If $\gamma_1 > \gamma_0(1-\zeta\gamma_0)$, then $D$ has exactly one root $\alpha_\omega \in (0,1)$, and $\omega$ is strictly increasing on $[0,\alpha_\omega)$ and strictly decreasing on $(\alpha_\omega, 1]$, with the closed form
\begin{equation}\label{eq:alphaphi}
\alpha_\omega \;=\; \frac{(1-\zeta\gamma_0) - \sqrt{(1-\zeta\gamma_0)(1-\zeta\gamma_0) - \zeta\big(\gamma_1 - \gamma_0 + \zeta\gamma_0^2\big)}}{\zeta\gamma_1}.
\end{equation}
\item[(ii)] If $\gamma_1 \leq \gamma_0(1-\zeta\gamma_0)$, then $D \leq 0$ on $[0,1]$ and $\omega$ is weakly decreasing throughout, with strictly negative derivative except possibly at zero.
\end{itemize}
\end{lemma}

The condition in part (i) tells us when the expansion of managerial span initially outweighs task displacement in the demand for labor per unit of profit. For any differentiable common span, $\omega'(0)$ has the sign of $\gamma'(0)-\gamma_0(1-\zeta\gamma_0)$. This condition will be especially useful when the two abilities are perfectly aligned.

The wage share $wL/Y=e_\ell$ follows a different path. It starts at $\zeta\gamma_0$, has initial slope $\zeta(\gamma_1-\gamma_0)$, and falls to zero at full automation. Under linear span, its maximum is interior if and only if $\gamma_1>\gamma_0$. Otherwise it declines from the outset. The distinction between a factor share and the number of employees is particularly important when many people work for themselves \citep{Gollin2002}.

\subsection{The fall}

\begin{proposition}[Fall of employment]\label{prop:collapse}
Under Assumption~\ref{ass:parameters}, for any $\rho\in[0,1]$ and $\tau\in[0,1)$, aggregate efficiency labor $L$ and the population employee share $\mu_W$ converge to zero as $\alpha\to1$. The employee share of the workforce $s$ also converges to zero because the limiting share of entrepreneurs is positive.
\end{proposition}

With a positive tax rate, the argument does not depend on the ability distribution. Employees earn at least as much after tax as they would receive in transfers. Hence $(1-\tau)e_\ell Y\geq T\mu_W$. The budget implies $T\geq\tau(1-\bar\eta)Y$, so
\[
 \mu_W\leq\frac{(1-\tau)e_\ell}{\tau(1-\bar\eta)}\longrightarrow0.
\]
At zero tax everyone participates. For $\rho<1$, if the diagonal crossing stayed bounded away from zero along a sequence approaching full automation, the independent component would supply a positive amount of efficiency labor along that sequence. This would contradict \eqref{eq:E1}. Thus $\tebar\to0$ and every fixed type with positive entrepreneurial ability eventually prefers entrepreneurship to employment. At $\rho=1$ the same limit follows from \eqref{eq:pole1}.

The rates of decline can differ substantially. At positive tax rates, $L\leq\mu_W$ and the positive limit of $L/e_\ell$ derived in Appendix~\ref{app:proofs} imply $\mu_W=\Theta(e_\ell)$. At zero tax under perfect alignment, $\mu_W=\Theta((1-\alpha)^{a/(\bbar+a)})$. Evaluating this exponent at the calibrated technology and ability distribution gives $\CollapseExp$. Employment can therefore remain substantial until automation is very nearly complete.

\subsection{The rise}

Under perfect alignment we can separate the effects of changes in labor demand per unit of profit, $\omega$, and in the elasticity of profit with respect to ability, $\beta$.

\begin{proposition}[Rise in the aligned case]\label{prop:rise}
Let $\rho=1$, $a>0$, and $\tau\in[0,1)$. Consider a differentiable, nondecreasing common span with $1<\beta<\infty$ throughout the path. For $\alpha<1$, write $\mu_W=x^{a/(\beta+a)}(1-\varphi^a)$ with $x=\kap_a/(\beta+a+\kap_a)$ as in Proposition~\ref{prop:pole1}. For given $(\tau,a)$, the following properties hold.
\begin{itemize}[itemsep=1pt]
\item[(i)] Both $\partial\mu_W/\partial\omega$ and $\partial\mu_W/\partial\beta$ are strictly positive.
\item[(ii)] Wherever $\omega'\geq0$, we have $\beta'>0$ and $\mu_W'>0$. In particular, $\gamma'(0)\geq\gamma_0(1-\zeta\gamma_0)$ suffices for an initial rise.
\item[(iii)] Under the linear specification with $\gamma_1>\gamma_0(1-\zeta\gamma_0)$, $\mu_W$ rises strictly on $[0,\alpha_\omega]$ and the peaks satisfy $\alpha_{e_\ell}<\alpha_\omega<\alpha_P$, where $\alpha_{e_\ell}$ maximizes the wage share.
\end{itemize}
\end{proposition}

A higher $\omega$ raises $\tebar$ and weakly reduces the ratio $\varphi=\twbar/\tebar$. Both changes favor wage employment. A higher $\beta$ at fixed $\omega$ raises the relative profitability of the most productive firms and induces some marginal proprietors to become employees. This second effect explains why wage employment is still rising when $\omega$ reaches its interior maximum.

\subsubsection*{The rise for all ability correlations}

Away from perfect alignment, entry decisions depend on both abilities. Changes in who takes wage work can therefore move the number of employees and the efficiency units they supply in different directions. We use a condition on the wage share $e_\ell=wL/Y$ that controls both margins.

\begin{theorem}[Rise of wage employment]\label{thm:riseall}
Under Assumption~\ref{ass:parameters}, fix any $a>0$, $\rho\in[0,1]$ and $\tau\in[0,1)$. At any $\alpha<1$ where $e_\ell'(\alpha)\geq0$, both employment shares have strictly positive right derivatives,
\[
 D_+\mu_W(\alpha)>0,\qquad D_+s(\alpha)>0 .
\]
In particular, $\gamma_1\geq\gamma_0$ suffices at $\alpha=0$. The local result also holds for a continuously differentiable common span with $1<\beta<\infty$, under $(1-\alpha)\gamma'(\alpha)\geq\gamma(\alpha)$.
\end{theorem}

The condition says that the expansion of managerial span at least offsets the loss of labor tasks in the wage share. Even at equality employment rises. To see why, write profits in wage units. As $\beta$ rises, the proportional change in profit is greater for more productive entrepreneurs. Among agents on the boundary between entry and wage work, those with higher worker ability therefore experience a more favorable change in the return to entry. This puts a bound on how much efficiency labor can rise without an increase in headcount. The budget condition governs the simultaneous movement into or out of transfers. Appendix~\ref{app:riseall} combines these restrictions with the fact that $L$ relative to profits in wage units must grow at least as fast as $\beta$.

Away from perfect alignment, the weaker condition in Proposition~\ref{prop:rise} need not imply an initial rise. For example, take $(\varepsilon,\gamma_0,\gamma_1,a,\rho,\tau)=(2.5,0.9,0.415,0.2,0.25,0.9)$. Then $\gamma_1=0.415$ exceeds the aligned threshold $\gamma_0(1-\zeta\gamma_0)=0.414$. Yet numerical differentiation of the equilibrium system gives $\mu_W'(0)\simeq-0.0001004$ and $s'(0)\simeq0.01498$. The high tax rate in this example illustrates why a restriction on $\omega'$ alone cannot guarantee a rise in the population employee share.

\begin{corollary}[The labor bubble]\label{cor:bubble}
Under the linear specification, if $\gamma_1\geq\gamma_0$, the economy exhibits a labor bubble for every $\rho\in[0,1]$ and $\tau\in[0,1)$. Moreover,
\[
 \alpha_{e_\ell}=\frac{\gamma_1-\gamma_0}{2\gamma_1}
 <\min\{\alpha_P,\alpha_S\}.
\]
At $\rho=1$ the weaker condition $\gamma_1\geq\gamma_0(1-\zeta\gamma_0)$ suffices for a labor bubble.
\end{corollary}

\begin{proof}
Both shares are continuous by Proposition~\ref{prop:equilibrium} and extend continuously to zero at $\alpha=1$ by Proposition~\ref{prop:collapse}. Theorem~\ref{thm:riseall} gives positive right derivatives up to and including $\alpha_{e_\ell}$. Neither share can attain a maximum at such a point, since a slightly higher $\alpha$ raises it. Both maxima are therefore interior and strictly later. For the last claim apply Proposition~\ref{prop:rise}(ii) at zero.
\end{proof}

\begin{figure}[t]
\centering
\includegraphics[width=0.78\textwidth]{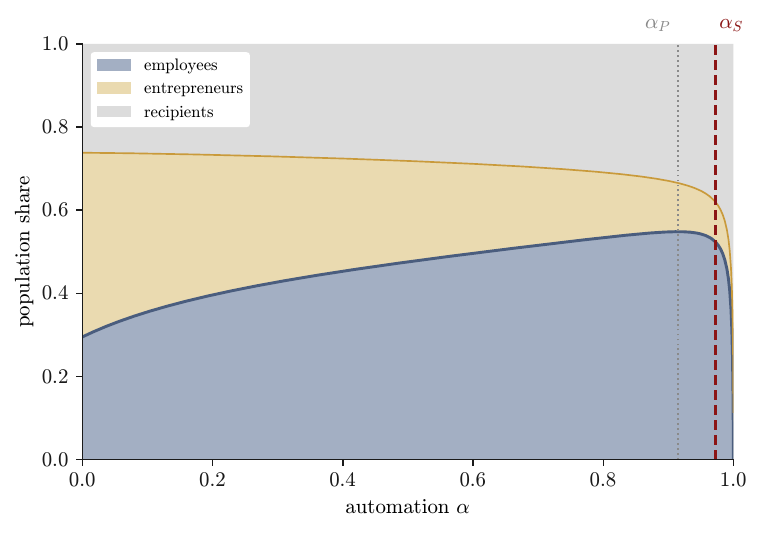}
\caption{Population shares of employees, entrepreneurs, and transfer recipients. The dotted line marks the maximum population employee share, $\MuWP$ at $\alpha_P=\AlphaP$. The dashed line marks the maximum employee share of the workforce, $\SMax$ at $\alpha_S=\AlphaS$. Between these peaks, the number of proprietors falls faster in proportional terms than the number of employees.}
\label{fig:bubble}
\end{figure}

\section{Two Abilities and the Height of the Peak}\label{sec:correlation}

Theorem~\ref{thm:riseall} establishes the initial rise for every correlation under a common slope condition. At the baseline parameters, $\gamma_1=\RiseLhs>\gamma_0=\CalGammaZero$. The wage share peaks at $\alpha\simeq0.310$, well before either employment peak. Evaluating the derivative formulas in Appendix~\ref{app:riseall} gives $\mu_W'(0)\simeq0.766$ and $s'(0)\simeq1.043$. We next ask how the height of the composition peak and the selection of entrepreneurs vary with the correlation.

We check the derivatives against numerical forward differences for $216$ parameter combinations. Holding $\gamma(1)=0.995$ and $\varepsilon=25$ fixed, we vary four parameters over the grid
\[
\rho\in\{0,1/8,\ldots,7/8\},\; a\in\{0.38,0.5,1\},\;
\gamma_0\in\{0.2,0.26,0.32\},\; \tau\in\{0.02,0.047,0.10\}.
\]
All cases satisfy $\gamma_1>\gamma_0$. The smallest initial derivatives are $0.241$ for $\mu_W$ and $0.379$ for $s$.
\subsection{Alignment and peak workforce composition}

Under perfect alignment, the entrepreneurs are precisely the agents with ability above $\tebar$, up to ties. With independent draws and $\tau>0$, some entrepreneurs have $\tw<\twbar$ and would receive transfers if they could no longer run a firm. Some agents have high entrepreneurial ability but earn even more as employees. As $\rho$ changes, the cutoffs also adjust. We therefore solve for the peak share in each economy.

\begin{figure}[t]
\centering
\includegraphics[width=0.72\textwidth]{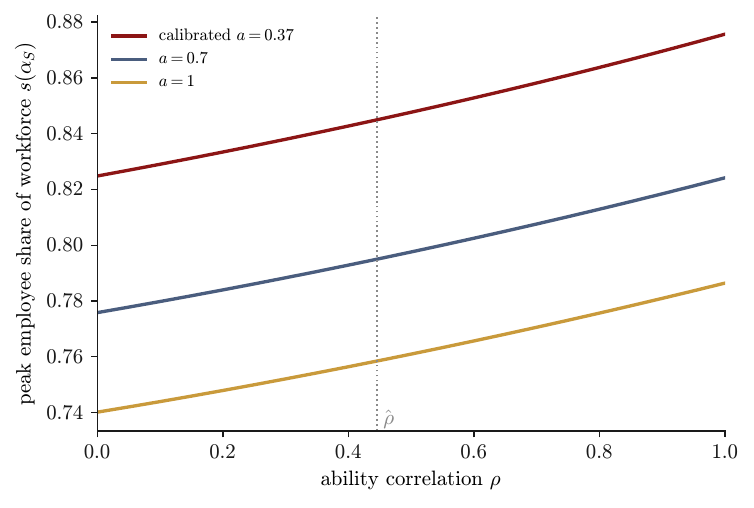}
\caption{Peak employee share of the workforce, $\max_\alpha s(\alpha)$, as a function of the ability correlation $\rho$, for the calibrated tail parameter and two alternatives, holding the calibrated technology and tax rate fixed. We maximize $s$ numerically for each $\rho$. The figure uses $a=0.7$ as the intermediate case, while the grid in Numerical Finding~\ref{nf:monotone} uses $a=0.5$. The vertical dotted line marks the calibrated $\hat\rho = 0.45$. All three curves are increasing on the plotted grid.}
\label{fig:peak_rho}
\end{figure}

\begin{numfinding}[Peak composition rises with alignment]\label{nf:monotone}
We consider $27$ combinations of $a\in\{\hat a,0.5,1\}$, $\gamma_0\in\{0.20,\hat\gamma_0,0.32\}$, and $\tau\in\{0.02,\hat\tau,0.10\}$, fixing $\varepsilon=25$ and $\gamma(1)=0.995$. Hats denote unrounded baseline estimates. In each case, $s(\alpha_S)$ increases strictly across nine equally spaced values of $\rho$ from zero to one. Figure~\ref{fig:peak_rho} illustrates the relation at the calibrated technology and tax rate for $a=\hat a$, $0.7$, and $1$. Table~\ref{tab:rho} shows that at the baseline values of the other parameters, the peak share increases from $\RhoTabSzero$ to $\RhoTabSone$ and the selection gap from $\RhoTabGapZero$ to $\RhoTabGapOne$ standard deviations.

Monotonicity can fail outside this region. Set $\varepsilon=11.631$, $\gamma_0=0.277$, $\gamma_1=0.561$, $a=0.722$, and $\tau=0.238$. The estimated peak shares at $\rho=0,1/6,1$ are $0.4475$, $0.4445$, and $0.5354$, respectively.
\end{numfinding}

\begin{table}[t]
\centering
\caption{The correlation, the peak, and selection}
\label{tab:rho}
\begin{tabular}{>{$}c<{$}>{$}c<{$}>{$}c<{$}}
\toprule
\multicolumn{1}{c}{$\rho$} & \multicolumn{1}{c}{$\max_\alpha s$} & \multicolumn{1}{c}{selection gap $\Delta$ (SD)} \\
\midrule
\RhoRowA \\
\RhoRowB \\
\RhoRowC \\
\RhoRowD \\
\RhoRowE \\
\bottomrule
\end{tabular}
\parbox{0.76\textwidth}{\footnotesize \vspace{2pt} Each row holds the other parameters at baseline values and evaluates $\Delta$ at the row's own maximizer of $s$. The middle row uses $\hat\rho\simeq0.4457$.}
\end{table}

\subsection{Entrepreneurial selection and the ability correlation}\label{sec:selection}

A high peak employee share could reflect either the technology or the correlation between abilities. To help distinguish these explanations, we use the difference in mean worker ability between entrepreneurs and employees, measured in population standard deviations,
\begin{equation}\label{eq:selgap}
\Delta \;\equiv\; \frac{\E[\tw \mid \mE] - \E[\tw \mid \mW]}{\mathrm{sd}(\tw)}.
\end{equation}
Under alignment, entrepreneurs would be the most productive employees. At the baseline technology and tax rate, the gap at $\alpha_S$ is $\RhoTabGapOne$ standard deviations. Under independence, higher worker ability makes wage employment more attractive at any given entrepreneurial ability. The probability of running a firm weakly decreases with $\tw$, while the probability of working for a wage weakly increases. The resulting gap is $\RhoTabGapZero$ standard deviations. Our positive but much smaller target lies between these values (Section~\ref{sec:seltarget}). Appendix~\ref{app:selgap} derives the gap and compares it with a simulation.

\subsection{Who are the entrepreneurs at the peak?}\label{sec:necessity}

A specialist may run a firm because of exceptional entrepreneurial ability or because the alternatives pay little. To distinguish these possibilities, we ask what each entrepreneur would do if that person alone lost the option to operate a firm. We hold prices and the transfer fixed.

\begin{definition}[Counterfactual occupation]\label{def:counterfactual}
An entrepreneur is \emph{worker viable} if $\tw\geq\twbar$ and would take a wage job in the absence of entrepreneurship. An entrepreneur is \emph{worker nonviable} if $\tw<\twbar$ and would instead receive the transfer.
\end{definition}

At the calibrated composition peak, $\EntGenPct$ percent of entrepreneurs are generalists and $\EntSpecPct$ percent are specialists. In the counterfactual, $\EntCfWPct$ percent would choose wage work and $\EntCfRPct$ percent would choose the transfer. At this peak $\tebar>\twbar$, so all generalist entrepreneurs have worker ability above the participation cutoff. Those who would choose the transfer are therefore all specialists. The counterfactual measures the attractiveness of wage work at prevailing prices.

\section{The Post-Labor Economy}\label{sec:postlabor}

\subsection{Terminal limits for the general power marginal}

As $\alpha\to1$, $e_\ell\to0$, $\eta\to\bar\eta=\zeta(\gamma_0+\gamma_1)$ and $\beta\to\bbar=\zeta/(1-\bar\eta)$. The terminal choice is between running a firm and taking the transfer. The relevant threshold is therefore the limit of $c(\alpha)$, defined in Section~\ref{sec:equilibrium}. We distinguish it from the diagonal crossing $\tebar$ in \eqref{eq:cutoffs}.

\begin{proposition}[Post-labor limits]\label{prop:postlabor}
Fix $\tau \in (0,1)$ and let $X \equiv \dfrac{\tau a}{a + \bbar - \tau\bbar}$. As $\alpha \to 1$, the following limits hold for every $\rho\in[0,1]$.
\begin{equation}\label{eq:terminal}
\begin{gathered}
c(\alpha) \to \cinf = X^{\frac{1}{a+\bbar}}, \qquad
\mu_R \to \mu_{R,\infty} = X^{\frac{a}{a+\bbar}}, \qquad
\mu_E \to 1 - \mu_{R,\infty}, \\
Y \to Y_\infty = \left(\frac{a(1-\tau)}{a+\bbar-\tau\bbar}\right)^{\!1/\bbar},
\end{gathered}
\end{equation}
and $T\to T_\infty=\tau(1-\bar\eta)Y_\infty/\mu_{R,\infty}>0$. The diagonal crossing satisfies
\[
 \lim_{\alpha\to1}\tebar=
 \begin{cases}
   \cinf^{\,\bbar/(\bbar-1)}, & 0\leq\rho<1,\\
   \cinf, & \rho=1.
 \end{cases}
\]
If $\tau=0$, then $\mu_R\equiv0$, $\tebar\to0$, $\mu_E\to1$, $Y\to [a/(a+\bbar)]^{1/\bbar}$, and both the wage and the transfer converge to zero.
\end{proposition}

\subsection{An invariance theorem}

\begin{theorem}[Terminal invariance of output, composition, and the fiscal frontier]\label{thm:invariance}
Fix terminal technology and demand. For each $\tau\in(0,1)$, terminal output $Y_\infty$, the occupational shares $(\mu_{E,\infty},\mu_{R,\infty})$ and the transfer $T_\infty$ are invariant to $\rho$. Thus the entire fiscal frontier in Section~\ref{sec:frontier} is invariant to $\rho$. More generally, in the economy with $\alpha=1$, these objects are the same for all joint ability distributions with the same entrepreneurial marginal.
\end{theorem}

At $\alpha=1$ production uses no labor. Entry depends on whether $(1-\tau)\pi(\te)$ exceeds $T$, so only the marginal distribution of $\te$ matters for the terminal allocation. Numerical solutions illustrate convergence to the same allocation for $\rho\in\{0,0.25,\hat\rho,0.75,1\}$.

The limiting wage still depends on who works just before full automation. The participation condition gives $w=T/[(1-\tau)\twbar]$. The joint distribution matters because it determines how high the worker ability of the last employees can be.

\begin{proposition}[The limiting wage and the joint distribution of abilities]\label{prop:wagefloor}
Fix $\tau\in(0,1)$. The limiting wage as $\alpha\to1$ depends on the ability distribution.
\begin{itemize}[itemsep=1pt]
\item[(i)] For every $\rho \in [0,1)$, the participation cutoff $\twbar \to 1$ and the wage converges to
\begin{equation}\label{eq:wfloor_lt1}
w_\infty \;=\; \frac{T_\infty}{1-\tau}.
\end{equation}
\item[(ii)] In the aligned case $\rho = 1$, the last employees sit on the diagonal just below the entry cutoff, $\twbar \to \cinf < 1$, and
\begin{equation}\label{eq:wfloor_eq1}
w_\infty \;=\; \frac{T_\infty}{(1-\tau)\,\cinf} \;>\; \frac{T_\infty}{1-\tau}.
\end{equation}
\end{itemize}
For $\tau>0$ the limiting wage is positive and jumps by a factor of $1/\cinf$ at $\rho=1$. For $\tau=0$ it is zero at every correlation.
\end{proposition}

With any positive independent component, some agents have worker ability close to one but low entrepreneurial ability. They are the last employees. Under perfect alignment the last employees lie between $\twbar$ and $\tebar$, both of which converge to $\cinf$. At the calibrated parameters the limiting wages are $\FloorLo$ for $\rho<1$ and $\FloorHi$ for $\rho=1$. The former divided by the latter equals $\cinf=\TermTebar$ before rounding. At each $\alpha<1$, the current transfer sets a lower bound on net wage earnings, $(1-\tau)w\tw\geq T$. This bound varies with $\alpha$. At $\alpha=1$ production requires no labor and market clearing no longer pins down a unique wage.

\begin{corollary}[Terminal composition is a policy choice]\label{cor:composition}
The limiting recipient share $\mu_{R,\infty}(\tau)=X(\tau)^{a/(a+\bbar)}$ is continuous and strictly increasing in $\tau$ on $(0,1)$. It approaches zero as $\tau\to0$ and one as $\tau\to1$. Thus every interior division of the population between entrepreneurs and recipients is attainable by choosing the tax rate.
\end{corollary}

\subsection{The terminal fiscal frontier}\label{sec:frontier}

At full automation, the wage bill is zero and only entrepreneurial profits are taxed. Revenue is $\mathrm{Rev}(\tau) = \tau(1-\bar\eta)Y_\infty(\tau)$ and the transfer per recipient is $T_\infty(\tau) = \mathrm{Rev}(\tau)/\mu_{R,\infty}(\tau)$. Both are hump-shaped in $\tau$, and their maximizers have closed forms for the general power marginal.

\begin{proposition}[Two Laffer curves, general $a$]\label{prop:frontier}
The revenue-maximizing and transfer-maximizing rates are the smaller roots of the quadratics
\begin{align}
\bbar^2\tau^2 \;-\; \big(a\bbar + a + 2\bbar^2\big)\tau \;+\; \bbar(a+\bbar) &= 0
\nonumber\\
\Longrightarrow\quad
\tau^*_R &= \frac{a\bbar + a + 2\bbar^2 - \sqrt{a\,(a\bbar^2 + 2a\bbar + a + 4\bbar^2)}}{2\bbar^2},
\label{eq:tauR}\\[4pt]
\bbar^2\tau^2 \;-\; \big(a + 2\bbar^2\big)\tau \;+\; \bbar^2 &= 0
\nonumber\\
\Longrightarrow\quad
\tau^*_T &= \frac{a + 2\bbar^2 - \sqrt{a\,(a + 4\bbar^2)}}{2\bbar^2}.
\label{eq:tauT}
\end{align}
Both rates lie in $(0,1)$ and increase strictly in the terminal profit elasticity $\bbar$. Moreover, $\tau^*_T<\tau^*_R$. At the transfer maximum, the number of recipients is increasing, so revenue is still rising.
\end{proposition}

\begin{figure}[t]
\centering
\includegraphics[width=0.74\textwidth]{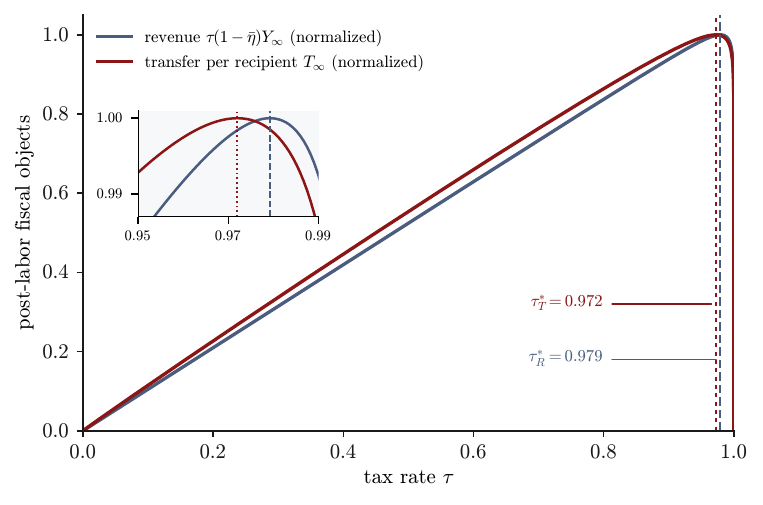}
\caption{The terminal fiscal frontier at the calibrated marginal ($a = 0.37$, $\bbar = 21.4$). Revenue and transfer per recipient, each normalized by its maximum, as functions of the tax rate, with the closed-form maximizers \eqref{eq:tauR} and \eqref{eq:tauT} marked. The inset shows the two maxima. Both curves approach zero as $\tau\to1$.}
\label{fig:taxes}
\end{figure}

At $(a,\bbar)=(\CalA,\CalBetaBar)$ the revenue and transfer maxima occur at $\tau^*_R=\TauR$ and $\tau^*_T=\TauT$, respectively. Under a uniform ability distribution ($a=1$), the corresponding rates are $\TauRUnif$ and $\TauTUnif$. Figure~\ref{fig:taxes} shows why the transfer peaks first. Between the two maxima, revenue is still rising, but the number of recipients grows faster in percentage terms. As the tax rate approaches one, output and both fiscal measures approach zero.

The comparative static in $\bbar$ compares economies with different terminal technologies at a given demand elasticity. Earlier in the transition, changes in taxes also affect wage employment and the wage tax base.

\section{Capital Ownership and Income Inequality}\label{sec:distribution}

\subsection{Factor shares along the transition}\label{sec:shares}

\begin{figure}[t]
\centering
\includegraphics[width=0.98\textwidth]{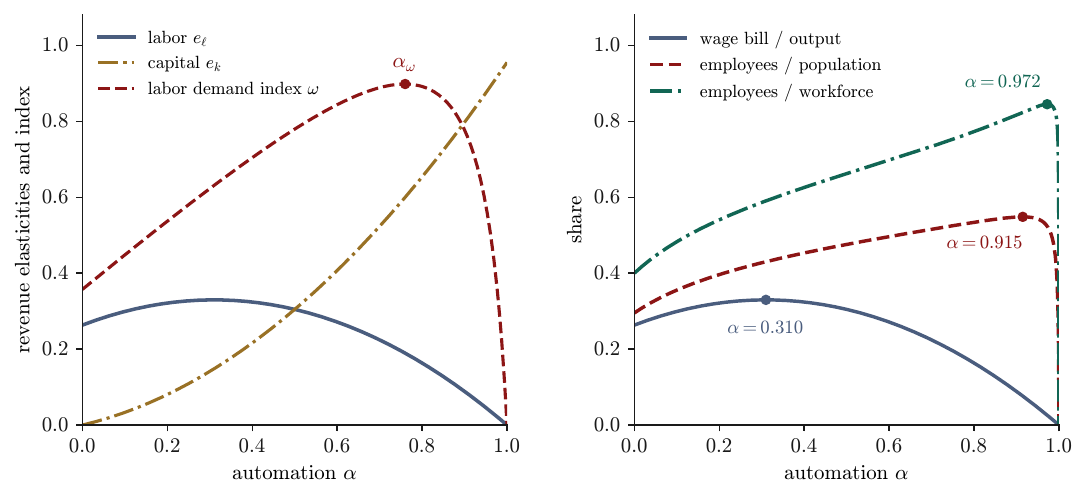}
\caption{The left panel shows the revenue elasticities of labor and capital and the labor demand index $\omega$. The right panel compares the wage share of output, the population share of employees, and the employee share of the workforce. The labels give the fraction of tasks automated at each peak in the baseline calibration.}
\label{fig:shares_wage}
\end{figure}

At the calibrated parameters, the share of output paid as wages begins at $\zeta\gamma_0\simeq0.26$, rises to its maximum at $\alpha\simeq0.31$, and then falls to zero. The capital share rises from zero to $\bar\eta$, and the profit share falls from $1-\zeta\gamma_0$ to $1-\bar\eta$ (Figure~\ref{fig:shares_wage}).

In the baseline, the fraction of the population earning wages rises from $43.0$ percent when the wage share peaks to $\MuWPpct$ percent at the population employment peak ($\alpha_P=\AlphaP$). Over this interval, average earnings per employee fall from $76.6$ to $13.9$ percent of output per person. The wage share therefore falls from $33.0$ to $7.6$ percent.

Since the economy uses no capital at $\alpha=0$, initial incomes are independent of capital ownership.

\subsection{Capital ownership and the distribution of income}

We vary capital ownership while holding occupational choices and prices fixed, as permitted by Lemma~\ref{lem:ownership}. A fraction $\chi$ of agents, selected independently of ability, owns the capital stock in equal shares. Each owner receives $e_kY/\chi$ in untaxed capital income in addition to after-tax occupational income. We simulate $400{,}000$ agents, using the same random draws across scenarios. We approximate the endpoints with $\alpha=10^{-9}$ and $\alpha=1-10^{-6}$.

\begin{figure}[t]
\centering
\includegraphics[width=0.72\textwidth]{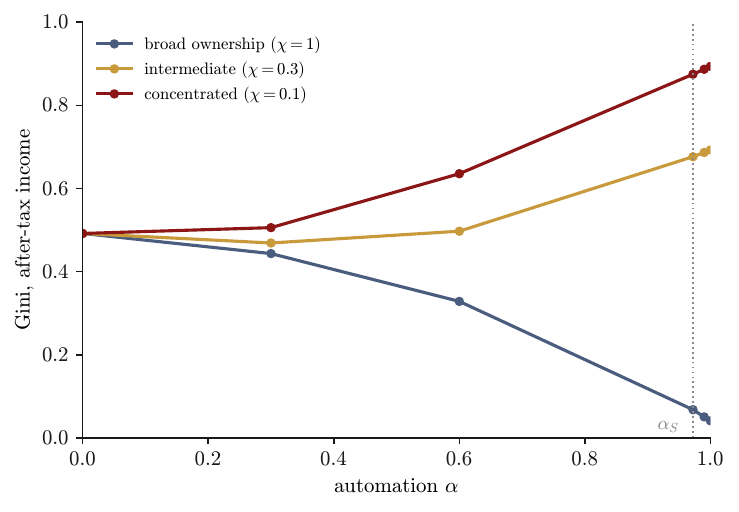}
\caption{Gini coefficients of after-tax income when the fraction $\chi$ owning capital is $1$, $0.3$, or $0.1$. Owners hold equal shares. The markers show simulation results, with straight lines connecting adjacent points. The vertical line marks the peak employee share of the workforce.}
\label{fig:gini}
\end{figure}

The initial Gini coefficient is $\GiniStart$ in all three scenarios (Figure~\ref{fig:gini}). With equal ownership, the growing capital dividend is the same for everyone. The Gini falls at each reported point, reaching $\GiniPeakFull$ at the composition peak and $\GiniTermFull$ near full automation. When $30$ percent of agents own the capital, the corresponding values are $\GiniPeakMid$ and $\GiniTermMid$. When just $10$ percent own it, they are $\GiniPeakLow$ and $\GiniTermLow$. All three economies have the same employment, wages, and output at each level of automation. The differences in inequality arise entirely from the distribution of capital income.

\section{Quantitative Analysis}\label{sec:quantitative}

\subsection{Parameters and targets}

We fix the elasticity of demand at $\varepsilon=25$, which implies a Lerner index of $4$ percent. We set terminal span to $\gamma(1)=0.995$ to approximate constant returns to scale under full automation. Together these choices imply $\bbar=21.4$. Section~\ref{sec:sensitivity} varies each assumption in turn.

With $\gamma_1=0.995-\gamma_0$, we choose $(\gamma_0,\tau,a,\rho)$ to match four targets.
\begin{enumerate}[itemsep=1pt]
\item The employee share of the workforce peaks at $\max_\alpha s(\alpha)=0.845$. We use this value to represent a large employee majority. The treatment of incorporated owners varies across data sources \citep{Hipple2016,OECDSelfEmployment}.
\item The initial employee share is $s(0)=0.40$, representing an economy in which proprietorship and family enterprise predominate \citep{Lebergott1964}.
\item At the composition peak, entrepreneurs have mean worker ability $0.20$ standard deviations above that of employees ($\Delta=+0.20$). We discuss this benchmark below.
\item At the same peak, the fraction of the population working as employees or entrepreneurs is $\mu_W+\mu_E=0.62$. This is a stylized employment-to-population ratio. The model has no separate unemployment state.
\end{enumerate}
These targets describe a stylized economy. In particular, $0.845$ is below the $0.899$ share of U.S. workers outside self-employment in 2015 under the definition of \citet{Hipple2016}. Section~\ref{sec:holdout} examines what the model predicts when we omit the peak-share target.

The numerical evidence supports local identification at the calibrated solution. The numerical Jacobian in levels has full rank, with singular values $4.995$, $1.788$, $1.258$ and $0.228$. Table~\ref{tab:jacobian} reports semi-elasticities to compare the effects of equal proportional changes in parameters. The response of the selection gap to $\ln\rho$ is $1.12$, about seven times the next largest absolute response in that row. All four parameters are fitted jointly.

\subsection{The benchmark for the gap in worker ability}\label{sec:seltarget}

\citet[Table II, panel B]{LevineRubinstein2017} report early cognitive and noncognitive traits for respondents in the National Longitudinal Survey of Youth 1979. Incorporated business owners averaged $55.2$ on the Armed Forces Qualification Test percentile scale, compared with $50.0$ for salaried workers. They scored $0.20$ standard deviations higher on the Rosenberg self-esteem scale and $0.19$ standard deviations lower on the Rotter scale, indicating a stronger sense of internal control. The absolute gaps between unincorporated owners and salaried workers were smaller on all three measures.

We use incorporated owners as a proxy for employers. These traits give some indication of the direction and magnitude of selection, but they do not measure how productive the owners would have been as employees. We therefore use $+0.20$ as a benchmark for $\Delta$ and vary the target from $0.10$ to $0.40$. The fitted correlation ranges from $\SensRhoSelLo$ to $\SensRhoSelHi$ (Appendix~\ref{app:calibration}).

\subsection{Recalibration without the peak-share target}\label{sec:holdout}

To assess how closely the other targets constrain the peak share, we omit $\max_\alpha s(\alpha)$ and fix the tax rate at $\tau=\HoldTau$. We also change the point at which we match the ability gap and the participation rate. We choose $(\gamma_0,a,\rho)$ to match $s(0)=0.40$, $\Delta(\alpha_P)=0.20$, and $(\mu_W+\mu_E)(\alpha_P)=0.62$, evaluating the last two moments at the population employment peak $\alpha_P$ instead of the composition peak $\alpha_S$. At $\alpha_P$, transfers account for about $0.75$ percent of output by \eqref{eq:budget}.

The fitted parameters are $(\hat\gamma_0,\hat a,\hat\rho)=(\HoldGammaZero,\HoldA,\HoldRho)$. At $\alpha_P=\HoldAlphaP$, the employee share of the workforce is $\HoldSAtP$. It reaches its maximum of $\HoldSMax$ at $\alpha_S=\HoldAlphaS$. Both shares are within two percentage points of their baseline counterparts. The population employee share peaks at $\HoldMuWPk$, compared with $\MuWP$ in the baseline. Since we also fix the tax rate and change the timing of two targets, the comparison reflects all three changes. It provides a check on the calibration using related moments of the same economy.

\subsection{Calibrated parameters and the path}

\begin{table}[t]
\centering\small
\setlength{\tabcolsep}{3pt}
\caption{Calibrated parameters}
\label{tab:params}
\begin{tabular}{lcc}
\toprule
Parameter & Value & Determination \\
\midrule
Demand elasticity $\varepsilon$ & $25$ & fixed (four percent Lerner index) \\
Terminal span $\gamma(1)$ & $0.995$ & fixed (near-constant terminal returns) \\
Initial span $\gamma_0$ & $\CalGammaZero$ & moment matching \\
Span slope $\gamma_1$ & $\CalGammaOne$ & $= 0.995 - \gamma_0$ \\
Tax rate $\tau$ & $\CalTau$ & moment matching \\
Ability tail $a$ & $\CalA$ & moment matching \\
Ability correlation $\rho$ & $\CalRho$ & moment matching \\
\midrule
Implied $\beta(0)$, $\bbar$ & $\CalBetaZero$, $\CalBetaBar$ & \\
All correlations & $\gamma_1=\RiseLhs>\gamma_0=\CalGammaZero$ & satisfied \\
Alignment & $\gamma_1=\RiseLhs>\gamma_0(1-\zeta\gamma_0)=\RiseRhs$ & satisfied \\
\bottomrule
\end{tabular}
\end{table}

\begin{table}[t]
\centering
\caption{The calibrated path}
\label{tab:path}
\begin{tabular}{lccccccc}
\toprule
 & $\mu_R$ & $\mu_W$ & $\mu_E$ & $s$ & wage share & $\beta$ & $Y$ \\
\midrule
$\alpha = 0$ & $\MuRZ$ & $\MuWZ$ & $\MuEZ$ & $\ShareZ$ & $\WageShareZ$ & $\BetaZ$ & $\OutputZ$ \\
$\alpha_P = \AlphaP$ & $\MuRP$ & $\MuWP$ & $\MuEP$ & $\ShareP$ & $\WageShareP$ & $\BetaP$ & $\OutputP$ \\
$\alpha_S = \AlphaS$ & $\MuRS$ & $\MuWS$ & $\MuES$ & $\ShareS$ & $\WageShareS$ & $\BetaS$ & $\OutputS$ \\
$\alpha \to 1$ & $\TermMuR$ & $0$ & $\TermMuE$ & $0$ & $0$ & $\CalBetaBar$ & $\TermY$ \\
\bottomrule
\end{tabular}
\parbox{0.92\textwidth}{\footnotesize \vspace{2pt} Population masses, the employee share of the workforce $s$, the wage share of output, the profit elasticity, and the output index at the start of the path, the population employment peak $\alpha_P$, the workforce composition peak $\alpha_S$, and the terminal limit. The targets shown are $s(0) = \ShareZ$, $s(\alpha_S) = \SMax$, and participation $\mu_W + \mu_E = 0.620$ at $\alpha_S$.}
\end{table}

Tables~\ref{tab:params} and \ref{tab:path} report the baseline calibration. Initially, $60$ percent of the workforce runs a firm and $26$ percent of the population receives transfers. At $\alpha_P=\AlphaP$, employees account for $\MuWPpct$ percent of the population and $\SAtPpct$ percent of the workforce. Between $\alpha_P$ and $\alpha_S$, wage employment falls, but the number of proprietors falls faster in proportional terms. The employee share of the workforce thus continues to rise, reaching $\SMax$ at $\alpha_S=\AlphaS$.

In the limit, $\TermMuRpct$ percent of the population receive transfers and $\TermMuEpct$ percent run firms. Output initially dips from $\OutputZ$ to about $0.160$ before rising toward $\TermY$. Proposition~\ref{prop:wagefloor} gives the limiting wage. Among the outcomes we did not target are the fraction of entrepreneurs who would take a wage job at $\alpha_S$ ($\EntCfWPct$ percent) and the selection gaps at the two extreme correlations.

\subsection{Sensitivity}\label{sec:sensitivity}

Appendix~\ref{app:calibration} reports the Jacobian and recalibrations. Lowering the terminal span to $\gamma(1)=0.98$ preserves the exact fit with $\hat\rho=\SensRhoGbar$. Raising the target for the ability gap from $0.10$ to $0.40$ standard deviations raises $\hat\rho$ from $\SensRhoSelLo$ to $\SensRhoSelHi$.

The demand elasticity matters especially for the fitted tax rate. With $\varepsilon=10$, the Lerner index rises from $4$ to $10$ percent. Imposing the numerical lower bound $\tau\geq0.001$, the least-squares fit reaches that bound and delivers a peak employee share of $\SensEpsStall$ against the $0.845$ target. Lowering the bound to $0.0001$ yields an interior fit to all four targets at $\hat\tau\simeq0.000224$ ($0.0224$ percent). A larger markup is therefore consistent with the targeted employment structure in this exercise, but the fitted tax rate and ability distribution change substantially.

\subsection{The path in calendar time}\label{sec:calendar}

The model does not specify how fast automation proceeds. As an illustration, suppose $\alpha(t)=1/(1+e^{-g(t-t_m)})$. We choose $g$ and $t_m$ so that, on the rising part of the path, the employee share of the workforce is $0.55$ in 1900 and $0.83$ in 2015. These are illustrative values motivated by the long-run shift toward wage employment \citep{Lebergott1964,Hipple2016}. Neither is a direct estimate for the United States. In particular, the second is below the $0.899$ implied by the classification of \citet{Hipple2016}.

\begin{figure}[t]
\centering
\includegraphics[width=0.74\textwidth]{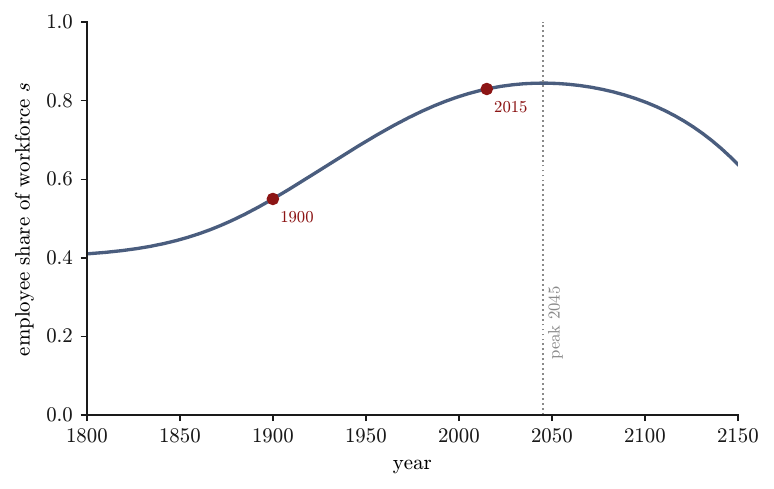}
\caption{Employee share of the workforce under an illustrative logistic path for automation. The two marked values in 1900 and 2015 determine the path. The vertical line marks the implied composition peak.}
\label{fig:dynamics}
\end{figure}

The fitted values are $g\simeq\DynG$ and $t_m\simeq\DynTm$. The population employee share peaks around 2010. The employee share of the workforce peaks in \DynPeakYear{} and is still about $64$ percent in 2150 (Figure~\ref{fig:dynamics}). These dates follow from the two assumed values and the logistic functional form.

\subsection{Robustness to the dependence structure}

\begin{figure}[t]
\centering
\includegraphics[width=0.74\textwidth]{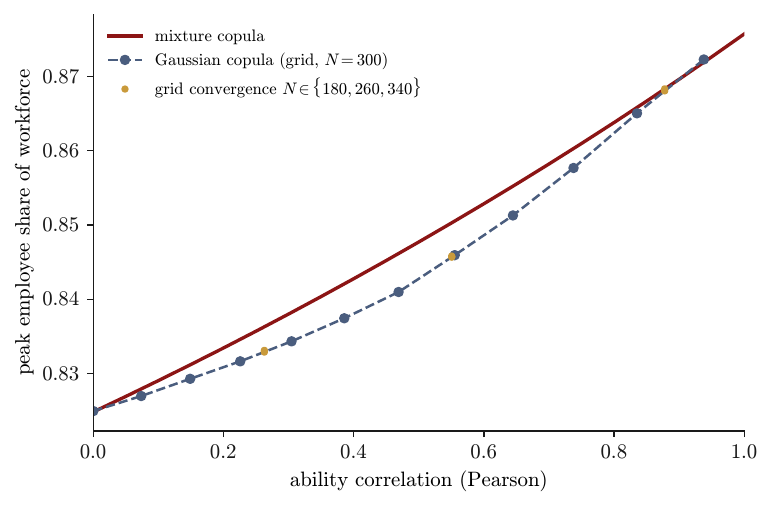}
\caption{Peak employee share of the workforce under the mixture and Gaussian copulas, plotted against the Pearson correlation of the two abilities. The Gaussian estimates use $N=300$. Small dots show estimates at $N\in\{180,260,340\}$ for three copula parameters to illustrate sensitivity to grid resolution.}
\label{fig:gaussian}
\end{figure}

The mixture puts positive probability on the diagonal whenever $\rho>0$. To see how much this matters, we replace the mixture with a Gaussian copula, keeping the power marginals and the other baseline parameters fixed. We integrate over the occupational regions numerically and solve the same two equilibrium equations. Figure~\ref{fig:gaussian} plots the peak employee share against the Pearson correlation of the abilities. The Gaussian estimates increase at each successive grid point, from $\GaussSLo$ at independence to $\GaussSHi$ at a correlation of $\GaussPearsonHi$, and track the mixture estimates closely.

For each Gaussian copula parameter, we search a grid on $[0.75,0.999]$ and refine the search near its highest value of $s$. The estimated height is more stable than the location of the peak. For three copula parameters, varying the integration resolution changes the estimated height by less than $0.0003$ and the location by up to about $0.007$. At independence the estimate with $N=340$ differs from the closed form by less than $0.0002$. This comparison concerns peak heights. Theorem~\ref{thm:riseall} applies to the mixture.

\section{Discussion and Extensions}\label{sec:discussion}

Two assumptions matter particularly for interpreting these results. We specify how quickly managerial span expands, and we hold fixed the institutions that determine who receives income as wage employment declines.

\paragraph{The timing of span gains.} Section~\ref{sec:technology} assumes that the adoption of more scalable production methods keeps pace with automation. Appendix~\ref{sec:foundations} considers a different source of span gains. If automated tasks require less supervision, much of the increase in span may come late in the transition. With the other parameters held fixed, this delays the composition peak and lowers it. After recalibration, both specifications match all four targets. Their wage shares behave differently, however. The baseline wage share rises initially, while the wage share under pure supervision savings falls throughout. Evidence on wage payments could therefore help distinguish the two accounts.

\paragraph{Proprietors' own labor.} The model assigns proprietors a managerial role. Farmers, artisans, and other self-employed workers often combine management with production. Allowing them to divide their time between the two activities could change the model's account of the early stages of automation.

\paragraph{Transfer design.} Only nonparticipants receive the transfer, which gives workers an alternative to accepting a low wage. A universal payment would leave occupational comparisons unchanged at given prices. A benefit that phases out with earnings would alter incentives at the participation margin. Allowing people to value time outside work would help assess how these designs affect welfare.

\paragraph{Ownership and accumulation.} Capital holdings are exogenous. Even if ownership were correlated with ability, income from given holdings would still cancel from occupational comparisons. A link between occupation and access to capital, or between saving and the aggregate stock, could introduce feedback from distribution to production.

\paragraph{Dynamics and policy.} Allowing firms to choose when to automate would link the pace of adoption to wages and taxes. A dynamic analysis could also allow households to accumulate capital. The tax rates in Section~\ref{sec:frontier} maximize terminal revenue or the transfer per recipient. A government choosing a tax path to maximize welfare would also have to account for how current policy affects adoption and saving.

\paragraph{Measurement.} Linked records on earnings before and after entry into business ownership could help us assess the benchmark for the gap in worker ability. Information on the number of workers a manager supervises and the tasks that firms automate could help distinguish changes in managerial span from changes in the task mix.

\section{Conclusion}\label{sec:conclusion}

Our analysis suggests that mass wage employment may be a historically contingent feature of market economies. An entrepreneur who can oversee more production may initially hire more employees even as some tasks are automated. When automation is nearly complete, even a large span of control cannot sustain demand for employees.

For every ability correlation in our mixture, a nonnegative initial slope of the wage share of output suffices for both measures of wage employment to rise initially. With linear span, both employment measures then peak strictly after the wage share. In our calibration, the wage share starts to fall long before the population share of employees does. The selection of entrepreneurs helps determine how large a fraction of the population works for a wage.

As wage employment disappears, the distribution of entrepreneurial ability and the tax rate determine who runs firms and who receives transfers, given terminal technology and demand. With a positive tax rate, the wage per efficiency unit of labor remains bounded away from zero even as the wage bill vanishes. At full automation, taxes on entrepreneurial profits finance transfers. Raising the tax rate can increase revenue while reducing the transfer per recipient, as more people choose to receive transfers instead of running firms.

In our calibration, capital income accounts for most output near full automation. How widely that income is shared determines whether income inequality is higher or lower than before automation began.

\appendix

\section{Proofs}\label{app:proofs}

Throughout, $\zeta = (\varepsilon-1)/\varepsilon$, $\eta(\alpha) = \zeta\gamma(\alpha)$, $e_\ell = \zeta(1-\alpha)\gamma$, $e_k = \zeta\alpha\gamma$, $\beta = \zeta/(1-\eta)$, $\sigma = 1/(1-\eta)$, and $A = 1-\eta+e_\ell$.

\subsection{The correlation family and Assumption \ref{ass:parameters}}

\textbf{Correlation of the mixture copula.} Under \eqref{eq:copula} an agent is a generalist with probability $\rho$, in which case $\te = \tw = \theta \sim F$, and a specialist with probability $1-\rho$, in which case $\te \perp \tw$ with marginal $F$. Let $F$ have mean $m$ and variance $v$. Conditional on being a generalist, $\mathrm{Cov}(\te,\tw) = v$, whereas conditional on being a specialist, $\mathrm{Cov}(\te,\tw) = 0$. Since the mixing indicator is independent of the within-type draws and both types share the marginal $F$, the unconditional marginals are $F$ and, by the law of total covariance with constant conditional means,
\[
\mathrm{Cov}(\te,\tw) = \rho\, v + (1-\rho)\cdot 0 + 0 = \rho v,
\]
so the Pearson correlation is $\rho$. Applying the same argument to the uniform ranks $F(\te)$ and $F(\tw)$ gives Spearman correlation $\rho$. Both hold for every continuous $F$ with finite, positive variance. $\qed$

\textbf{Parameter restrictions.} Conditions (i) and (ii) make $\gamma$ positive and nondecreasing. Condition (iii) ensures $\eta<1$ throughout the path. Given (iii), $\beta>1$ if and only if $\eta>1/\varepsilon$. Since $\eta$ is minimized at zero, the latter inequality holds throughout if and only if $\varepsilon>1+1/\gamma_0$, which is (iv). The restrictions are independent. For example, $(\gamma_0,\gamma_1,\varepsilon)=(0.3,0.9,25)$ satisfies (iv) but violates (iii), whereas $(0.05,0.5,6)$ satisfies (iii) but violates (iv). $\qed$

\subsection{Proofs of Propositions \ref{prop:equilibrium} through \ref{prop:pole0}}\label{app:equilibrium}

\textbf{Firm behavior.} Revenue is $R=Y^{1/\varepsilon}\te^\zeta k^{e_k}\ell^{e_\ell}$. Profit maximization gives $rk=e_kR$ and $w\ell=e_\ell R$. Integrating over active firms and using goods and factor market clearing yields $wL=e_\ell Y$, $rK=e_kY$, and $\Pi=(1-\eta)Y$. Since $K=1$, each active firm uses $\ell=LR/Y$ and, when $\alpha>0$, $k=R/Y$. Substitution into revenue gives
\[
 R^{1-\eta}=\te^\zeta Y^{1/\varepsilon-\eta}L^{e_\ell}.
\]
The same expression holds at $\alpha=0$ after omitting the unused capital input. Raising both sides to the power $\sigma=1/(1-\eta)$ yields $R=\Lambda\te^\beta$, where $\Lambda=Y^{1-\beta}L^{e_\ell\sigma}$. Thus $\pi=(1-\eta)R$ and $Y=\Lambda S$, giving \eqref{eq:aggY}. The cutoff definitions and the budget then give \eqref{eq:E1} and \eqref{eq:E2}.

\textbf{(i) Entry at a fixed participation cutoff.} Fix $\twbar \in [0,1)$ and consider the residual
\[
\mathcal{R}(\tebar) \;=\; (1-\eta)\, L(\tebar)\,\tebar^{\,\beta-1} \;-\; e_\ell\, S(\tebar),
\]
where
\[
L = \!\!\int \tw\,\mathbf{1}\{\tw>g_{\tebar}(\te),\ \tw\geq\twbar\}\, dF_\rho,
\qquad
S = \!\!\int \te^{\beta}\,\mathbf{1}\{g_{\tebar}(\te) \geq \max(\tw, \twbar)\}\, dF_\rho,
\]
where $g_{\tebar}(\te)=\tebar^{1-\beta}\te^\beta$. Increasing $\tebar$ weakly expands the employee region and weakly shrinks the entrepreneur region for any joint distribution. Thus $L$ is nondecreasing and $S$ nonincreasing. The factor $\tebar^{\beta-1}$ is strictly increasing, so the residual increases strictly wherever $L>0$. Under \eqref{eq:copula} the boundaries carry zero probability, since each meets the diagonal in finitely many points and has zero area. Dominated convergence gives continuity in both cutoffs and in $\alpha<1$. As $\tebar\to0$, $S\to a/(a+\beta)$ and the residual is negative in the limit. As $\tebar\to\infty$, $S\to0$ and $L$ tends to the positive labor supply of the band $\{\tw\geq\twbar\}$. At a root $L$ and $S$ cannot both be zero since this band has positive mass. The root therefore exists, is unique and varies continuously by strict crossing.

\textbf{(ii) Existence.} Write $d=\tebar$, $u=\twbar$, and $c=(d^{\beta-1}u)^{1/\beta}$. At $\tau=0$, \eqref{eq:E2} implies $u=0$ because $\mu_R>0$ for $u>0$. Part (i) gives uniqueness and continuity. For $\tau>0$, define the budget residual
\[
 B(d,u)=(1-\tau)e_\ell u\mu_R-\tau AL .
\]
Along the entry solution $d(u)$ of part (i), $B(d(0),0)<0$. As $u\to1$, $L\leq\mu_W\leq1-u^a\to0$. The entry solution cannot tend to zero along a subsequence, since then $S\to a/(a+\beta)$, contradicting \eqref{eq:E1}. Hence $c$ stays bounded away from zero. A fixed square near the origin then consists of recipients, so $\liminf_{u\to1}B(d(u),u)>0$. Continuity yields a root. At a root $L,S>0$ by part (i). Equation \eqref{eq:aggY} gives a unique positive $Y$, and the factor payments and \eqref{eq:cutoffs} recover $w,r,T$. We prove uniqueness for the mixture after deriving the two component formulas.

\textbf{(iii) The two extreme cases.} At $\rho=1$ the population lies on the diagonal. For $\theta>0$, $g(\theta)\geq\theta$ exactly when $\theta\geq d$. Positive $L$ requires $u<d$ and positive $S$ requires $d<1$. Up to ties, the occupations form three intervals. Recipients occupy $[0,\twbar)$, employees occupy $[\twbar, \tebar)$, and entrepreneurs occupy $[\tebar, 1]$. For $F(\theta)=\theta^a$ this gives
\[
\mu_R = \twbar^{\,a}, \qquad
L = \frac{a}{a+1}\big(\tebar^{\,a+1} - \twbar^{\,a+1}\big), \qquad
S = \frac{a\big(1 - \tebar^{\,\beta+a}\big)}{\beta+a}.
\]
Substituting $L$ and $\mu_R$ into \eqref{eq:E2} and writing $\varphi = \twbar/\tebar$ gives $(1-\tau)e_\ell(a{+}1)\varphi^{a+1} = \tau a A (1 - \varphi^{a+1})$, which is \eqref{eq:pole1}'s second display. Substituting $L$ and $S$ into \eqref{eq:E1} gives
\[
\frac{\tebar^{\,\beta+a}}{1-\tebar^{\,\beta+a}}
= \frac{(a+1)\, e_\ell}{(\beta+a)(1-\eta)\big(1-\varphi^{a+1}\big)}
= \frac{\tau a A + (a+1)(1-\tau)e_\ell}{(\beta+a)(1-\tau)(1-\eta)}
= \frac{\kap_a}{\beta+a},
\]
using $1-\varphi^{a+1} = (a+1)(1-\tau)e_\ell/[\tau a A + (a+1)(1-\tau)e_\ell]$, which is \eqref{eq:pole1}'s first display. Dividing numerator and denominator of $\kap_a$ by $1-\eta$ and using $A/(1-\eta) = 1+\omega$, $e_\ell/(1-\eta) = \omega$ yields the affine form in \eqref{eq:kappa_a}. Also, $\varphi^{a+1} = \tau a (1+\omega)/[\tau a(1+\omega) + (a+1)(1-\tau)\omega]$ depends on $\alpha$ only through $\omega$ and is strictly decreasing in $\omega$ when $\tau > 0$ because $\omega/(1+\omega)$ is strictly increasing. Uniqueness in the aligned case follows because both displays are strict monotone maps of their unknowns.

\textbf{Independent abilities.} For $\rho=0$ write $d=\tebar$, $u=\twbar$ and $p=1+a+a/\beta$. At $d=1$, integration gives $L=a(1-u^p)/p$ and $S=L/\beta$. The entry residual is therefore $L(\zeta-e_\ell)/\beta$. By part (i), for any $u<1$ the solution has $d\leq1$ exactly when $e_\ell\leq\zeta$.

\emph{Case $e_\ell\leq\zeta$.} Here $t_\dagger=d^{(\beta-1)/\beta}\leq1$ solves $g(t_\dagger)=1$. Write $q=t_\dagger^a$. Since $c=t_\dagger u^{1/\beta}$, integration gives
\[
\mu_R = q\,\twbar^{\,p-1}, \qquad
L = \frac{a\,q\,(1-\twbar^{\,p})}{p}, \qquad
S = \frac{a\,q\,\tebar^{\,\beta-1}\,(1-\twbar^{\,p})}{p\,\beta} + \frac{a\,(1 - q\,\tebar^{\,\beta-1})}{\beta+a},
\]
where the $S$ decomposition splits the entrepreneur region at $t_\dagger$. Substituting $\mu_R$ and $L$ into \eqref{eq:E2}, the common factor $q$ cancels and the $\twbar$ terms separate into \eqref{eq:pole0}. Substituting into \eqref{eq:E1} and writing $U = \tebar^{(\beta-1)(\beta+a)/\beta}$, the entry condition is affine in $U$ with the unique solution
\[
U \;=\; \frac{e_\ell/(\beta+a)}{(\zeta - e_\ell)\,(1-\twbar^{\,p})/(p\beta) \;+\; e_\ell/(\beta+a)},
\]
which determines $\tebar$ uniquely, including at $\tau=0$.

\emph{Case $e_\ell>\zeta$.} Now $v=g(1)=d^{1-\beta}<1$. We must have $u<v$, since otherwise $S=0$ while $L>0$. Write $z=u/v$, so $c=z^{1/\beta}$. An agent with $\tw>v$ always works. For $u\leq\tw\leq v$ the agent works if $\te<(\tw/v)^{1/\beta}$. Integrating over these regions and over entrepreneurs with $\te\geq c$ and $\tw\leq v\te^\beta$ gives
\[
 \mu_R=v^a z^{p-1},\qquad
 L=\frac{a v^{a+1}}{p}(1-z^p)+\frac{a}{a+1}(1-v^{a+1}),\qquad
 S=\frac{a v^a}{p\beta}(1-z^p).
\]
Equation \eqref{eq:E1} gives $L=e_\ell vS/(1-\eta)$. Substitution in \eqref{eq:E2} yields $p(1-\tau)\zeta z^p=\tau aA(1-z^p)$. Substituting the expressions for $L$ and $S$ in \eqref{eq:E1} gives
\[
 \frac{1-v^{a+1}}{a+1}=\frac{v^{a+1}}{p}
       \left(\frac{e_\ell}{\zeta}-1\right)(1-z^p).
\]
These equations give the unique $z\in[0,1)$ and $v\in(0,1)$ in Proposition~\ref{prop:pole0}. At $e_\ell=\zeta$ the formulas agree with the first case at $v=d=1$. Continuity of the two extreme solutions follows from the formulas.

\textbf{Uniqueness and continuity for the mixture.} Let $0<\rho<1$ and $\tau>0$. Fix $d>0$. As $u$ increases, $\mu_R$ weakly increases and is positive for $u>0$, while $L$ weakly decreases. Thus $B(d,u)$ increases strictly. It is negative at $u=0$ and positive at $u=1$. Its unique zero $u(d)\in(0,1)$ depends continuously on $(d,\alpha)$ by strict crossing. On this budget curve, multiplying the entry residual by $\tau A/e_\ell>0$ gives
\[
 H(d)=(1-\tau)(1-\eta)z\mu_R-\tau AS,\qquad z=d^{\beta-1}u(d)=c^\beta .
\]
We show that $H$ is strictly increasing up to $d=1$ and that a positive rescaling is strictly increasing thereafter.

\emph{For $0<d\leq1$.} At fixed $u$, divide $B$ by $q=d^m$, where $m=a(\beta-1)/\beta$. The independent components of $\mu_R/q$ and $L/q$ are $u^{p-1}$ and $a(1-u^p)/p$, respectively, by the integration above. Those integrals apply at any $d\leq1$, even away from equilibrium. The diagonal components before weighting are
\[
 \frac{\mu_R^{\rm diag}}{q}=\min\{u^a/d^m,u^{a/\beta}\},\qquad
 \frac{L^{\rm diag}}{q}=\frac{a}{a+1}
       \max\{d^{a+1-m}-u^{a+1}d^{-m},0\}.
\]
Indeed, diagonal recipients satisfy $\theta<\min\{u,c\}$ and diagonal employees lie between $u$ and $d$ when $u<d$. At $u=d$ the employee interval collapses and both formulas for the diagonal recipient mass agree because $c=u=d$. Since $0<m<a$, the first expression is nonincreasing in $d$ and the second nondecreasing. Hence $B/q$ is nonincreasing in $d$ even as $d$ crosses $u$. It rises strictly in $u$, so its zero $u(d)$ is nondecreasing. Consequently $z$ rises strictly, the recipient region weakly expands, and the entrepreneur region weakly shrinks. Hence $H$ rises strictly.

\emph{For $d\geq1$.} Put $v=d^{1-\beta}$, so $u=vz$. At fixed $z>0$ with $vz\leq1$, raising $d$ lowers both $u$ and $g(\te)=v\te^\beta$ for $\te>0$. The recipient region shrinks weakly because $c=z^{1/\beta}$ is fixed and $u$ falls. The employee region expands weakly. Thus $B(d,vz)$ falls strictly. Since it rises strictly in $z$ for fixed $d$, its zero $z(d)$ rises strictly.

On the diagonal, up to ties, all agents below $u$ receive transfers and those above $u$ work. In the independent component the cutoff $c$ may exceed one away from equilibrium. Using the second integration above for $z<1$ and noting that nobody enters for $z\geq1$ gives
\[
 \frac{\mu_R}{v^a}=z^a\big[\rho+(1-\rho)\min\{1,z^{a/\beta}\}\big],
 \qquad
 \frac{S}{v^a}=(1-\rho)\frac{a}{p\beta}\max\{1-z^p,0\}.
\]
It follows that $H/v^a$ increases strictly with $z$ and hence with $d$.

\emph{Joining the two ranges.} Since $v=1$ at $d=1$, the two expressions $H$ and $H/v^a$ join continuously. The resulting strictly increasing function has the same zeros as the entry residual, hence a unique root $d^*$ by existence. Its signs on either side of $d^*$ persist for nearby $\alpha$ by joint continuity. Arbitrarily tight brackets thus give continuity of $d^*$ even at $d^*=1$. The budget root, integrals and prices are continuous by composition. $\qed$

\subsection{Proof of Proposition \ref{prop:collapse}}

\textbf{Case $\tau \in (0,1)$, any $\rho$.} Every employee weakly prefers employment to the transfer, so $(1-\tau)w\tw \geq T$ pointwise on the employee set. Integrating gives $(1-\tau)wL \geq T\mu_W$, and since $wL = e_\ell Y$,
\[
T\,\mu_W \;\leq\; (1-\tau)\, e_\ell\, Y .
\]
The budget gives $T\mu_R = \tau A Y$ with $\mu_R \leq 1$ and $A \geq 1-\eta \geq 1-\bar\eta > 0$, so $T \geq \tau(1-\bar\eta)Y$. Dividing,
\[
\mu_W \;\leq\; \frac{(1-\tau)\, e_\ell}{\tau\,(1-\bar\eta)} \;\longrightarrow\; 0
\qquad\text{as } \alpha \to 1,
\]
with $Y$ canceling entirely. The argument requires no bound on prices or output. Then $L \leq \mu_W \cdot 1 \to 0$ as well, and $s = \mu_W/(\mu_W+\mu_E) \to 0$ because $\mu_E \to 1 - \mu_{R,\infty} > 0$ by Proposition~\ref{prop:postlabor}.

\textbf{Case $\tau = 0$, $\rho \in [0,1)$.} Here $\twbar = 0$ and everyone participates. From \eqref{eq:E1}, $L\,\tebar^{\,\beta-1} = e_\ell S/(1-\eta) \leq e_\ell/(1-\bar\eta) \to 0$. Suppose, for contradiction, that $\tebar \geq c > 0$ with $c\leq1$ along a sequence $\alpha \to 1$. The employee region contains $\{\te \leq c/2,\ \tw \geq 1/2\}$ for all large $\alpha$ in the sequence. For $\te \leq c/2 \leq \tebar/2$ we have $g(\te) = \te\,(\te/\tebar)^{\beta-1} \leq (c/2)\,2^{-(\beta-1)} < 1/2$ since $\beta > 1$. The specialist block puts mass $(1-\rho)\,F(c/2)\,(1-F(1/2)) > 0$ on that rectangle, each member supplying at least $1/2$ efficiency unit, so $L$ is bounded below along the sequence. Also, $\tebar^{\,\beta-1} \geq c^{\,\bbar-1} > 0$ is bounded below as well since $\beta\leq\bbar$. This contradicts $L\,\tebar^{\beta-1} \to 0$. Hence $\tebar \to 0$. It follows that $g(\te) \to \infty$ pointwise for every $\te > 0$, the employee region empties, and $\mu_W \to 0$, with $\mu_E \to 1$ and $s \to 0$.

\textbf{Case $\tau = 0$, $\rho = 1$.} The closed form \eqref{eq:pole1} with $\varphi = 0$ gives $\kap_a = (a{+}1)\omega \to 0$ and $\tebar^{\,\beta+a} = \kap_a/(\beta+a+\kap_a) = \Theta(1-\alpha)$. Since $\beta-\bbar=O(1-\alpha)$ under linear span, replacing the exponent $a/(\beta+a)$ by its limit changes the power of $1-\alpha$ by a factor tending to one. Thus $\mu_W = \tebar^{\,a} = \Theta\big((1-\alpha)^{a/(\bbar+a)}\big) \to 0$. $\qed$

\subsection{Proof of Lemma \ref{lem:omega}}

For $\alpha<1$, write $\omega = \zeta(1-\alpha)\gamma/(1-\zeta\gamma)$ with $\gamma = \gamma_0+\gamma_1\alpha$. Then $(\ln\omega)' = -1/(1-\alpha) + \gamma'/\gamma + \zeta\gamma'/(1-\zeta\gamma)$, and multiplying by the positive quantity $(1-\alpha)\gamma(1-\zeta\gamma)$ shows $\mathrm{sign}\,\omega' = \mathrm{sign}\,D$ with $D$ as in \eqref{eq:Dquad}, an upward parabola in $\alpha$ (leading coefficient $\zeta\gamma_1^2 > 0$ when $\gamma_1 > 0$, while if $\gamma_1 = 0$, $D = -\gamma_0 + \zeta\gamma_0^2 < 0$ and $\omega$ is strictly decreasing, consistent with (ii)). At the endpoint we have
\begin{align*}
D(1) \;&=\; \zeta\gamma_1^2 - 2\gamma_1(1-\zeta\gamma_0) + \gamma_1 - \gamma_0 + \zeta\gamma_0^2
\\
\;&=\; \zeta(\gamma_0+\gamma_1)^2 - (\gamma_0+\gamma_1)
\;=\; (\gamma_0+\gamma_1)\big(\zeta(\gamma_0+\gamma_1) - 1\big) \;<\; 0
\end{align*}
by Assumption~\ref{ass:parameters}(iii). For $\gamma_1>0$, since the parabola is negative at $\alpha = 1$, the point $1$ lies strictly between its roots, so at most one root lies in $(0,1)$, and exactly one does if and only if $D(0) = \gamma_1 - \gamma_0(1-\zeta\gamma_0) > 0$, which is case (i). The root is \eqref{eq:alphaphi} by the quadratic formula. We have $D > 0$ to its left and $D < 0$ between the roots, so $\omega$ rises then falls. If $D(0) \leq 0$, both endpoints of $[0,1]$ lie weakly inside the root interval, so $D \leq 0$ on $[0,1]$ and $\omega$ is weakly decreasing, with negative derivative except possibly at zero, which is case (ii). For a general differentiable $\gamma$, the same computation at $\alpha = 0$ gives $\mathrm{sign}\,\omega'(0) = \mathrm{sign}\big(\gamma'(0) - \gamma_0(1-\zeta\gamma_0)\big)$. $\qed$

\subsection{Proof of Proposition \ref{prop:rise}}

In the aligned case, Proposition~\ref{prop:pole1} gives $\mu_W = \tebar^{\,a}(1-\varphi^{\,a}) = x^{\frac{a}{\beta+a}}\big(1-\varphi^a\big)$ with $x = \kap_a/(\beta+a+\kap_a)$, where $\kap_a$ is affine and strictly increasing in $\omega$ with slope $\kap_a'(\omega) = [\tau a + (a+1)(1-\tau)]/(1-\tau) > 0$, and $\varphi$ depends only on $(\omega,\tau,a)$, is nonincreasing in $\omega$, and does not depend on $\beta$. Hence $\ln\mu_W = \frac{a}{\beta+a}\big(\ln\kap_a - \ln(\beta+a+\kap_a)\big) + \ln(1-\varphi^a)$ is a smooth function $F(\omega,\beta)$ given $(\tau,a)$.

\textbf{(i) Both partial derivatives are positive.} For $\tau>0$, differentiation with respect to $\omega$ gives
\begin{align*}
F_\omega \;&=\; \frac{a}{\beta+a}\cdot\frac{\beta+a}{\kap_a(\beta+a+\kap_a)}\cdot\kap_a'(\omega)
\;-\; \frac{a\,\varphi^{a-1}\,\varphi'(\omega)}{1-\varphi^{a}}
\\
\;&=\; \frac{a\,\kap_a'(\omega)}{\kap_a(\beta+a+\kap_a)} \;-\; \frac{a\,\varphi^{a-1}\,\varphi'(\omega)}{1-\varphi^{a}} \;>\; 0,
\end{align*}
since the first term is strictly positive and $\varphi'(\omega) \leq 0$ makes the second nonnegative. At $\tau=0$ the term involving $\varphi$ is zero because $\varphi^a$ is identically zero. For the $\beta$-partial, with $u = \beta + a$ and $\kap_a$ fixed,
\begin{align*}
F_\beta \;&=\; \frac{\partial}{\partial u}\left[\frac{a\big(\ln\kap_a - \ln(u+\kap_a)\big)}{u}\right]
\;=\; \frac{a}{u^2}\left[\ln\frac{u+\kap_a}{\kap_a} - \frac{u}{u+\kap_a}\right]
\\
&=\; \frac{a\,\big(x - 1 - \ln x\big)}{(\beta+a)^2} \;>\; 0,
\end{align*}
using $u/(u+\kap_a) = 1-x$ and $\ln[(u+\kap_a)/\kap_a] = -\ln x$, and $\ln x < x - 1$ for $x \in (0,1)$.

\textbf{(ii)} By the chain rule $(\ln\mu_W)'=F_\omega\omega'+F_\beta\beta'$. For $\alpha<1$, $\omega'\geq0$ implies $(1-\alpha)\gamma'\geq\gamma(1-\zeta\gamma)>0$. Thus $\beta'=\zeta^2\gamma'/(1-\eta)^2>0$ wherever $\omega'\geq0$, and $\mu_W'>0$ there. In particular, $\gamma'(0)\geq\gamma_0(1-\zeta\gamma_0)$ suffices. Under the strict inequality for the linear span, Lemma~\ref{lem:omega}(i) gives $\omega'\geq0$ on $[0,\alpha_\omega]$. At the upper endpoint $\mu_W'=\mu_W F_\beta\beta'>0$. When $\omega'(0)<0$, the sign of $(\ln\mu_W)'(0)$ depends on the relative magnitudes of the two terms.

\textbf{(iii)} A direct computation gives the identity $\zeta\,D(\alpha) = (1-\eta)\,e_\ell' + e_\ell\,\eta'$. If $\gamma_1 > \gamma_0$, the wage share $e_\ell = \zeta(1-\alpha)\gamma$ peaks at $\alpha_{e_\ell} = (\gamma_1-\gamma_0)/(2\gamma_1)$, where $e_\ell' = 0$ and hence $\zeta D(\alpha_{e_\ell}) = e_\ell\,\eta' = e_\ell\,\zeta\gamma_1 > 0$, which places $\alpha_{e_\ell}$ strictly left of the sign change of $D$, so $\alpha_{e_\ell} < \alpha_\omega$. If $\gamma_1 \leq \gamma_0$ then $\alpha_{e_\ell} = 0 < \alpha_\omega$. By (ii), $\mu_W$ is strictly increasing through $\alpha_\omega$ and $\mu_W \to 0$ at $\alpha \to 1$ by Proposition~\ref{prop:collapse}, so every maximizer $\alpha_P$ of $\mu_W$ lies strictly inside $(\alpha_\omega, 1)$, giving the ordering $\alpha_{e_\ell} < \alpha_\omega < \alpha_P$. $\qed$

\subsection{Proof of Theorem~\ref{thm:riseall}}\label{app:riseall}
\begingroup
\clubpenalty=10000
\widowpenalty=10000
\displaywidowpenalty=10000

Fix $\alpha<1$ with $e_\ell'\geq0$. Since $e_\ell=\zeta(1-\alpha)\gamma$, we have $\gamma'>0$ and $\beta'>0$. A dot denotes differentiation with respect to $\log\beta$ along the path. Because $\omega/\beta=e_\ell/\zeta$,
\[
 \nu\equiv\dot\omega/\omega=1+\dot e_\ell/e_\ell\geq1 .
\]
We first derive the responses within a fixed configuration and then examine what happens when the configuration changes.

\textbf{Accounting in wage units.} Write $W=\mu_W$, $R=\mu_R$, $u=\twbar$, $d=\tebar$, $v=d^{1-\beta}$ and $y=g(\te)=v\te^\beta$. In this proof $y$ denotes operating profit in wage units. Aggregate profit in those units is $Q=vS$. Let $\lambda=Q/(L+Q)$. Equations \eqref{eq:E1} and \eqref{eq:E2} become
\[
 L=\omega Q,\qquad (1-\tau)uR=\tau(L+Q).
\]
For $\tau>0$, hold $y_0$ fixed at the current value of $u$ and put $C=\dot u/u$. For $\tau=0$, set $y_0=1$ and $C=0$ throughout. With $\ell(y)=\log(y/y_0)$, the change in log profit for a fixed type is
\[
 \dot y/y=\ell(y)-P,\qquad P=\log(v/y_0)-\dot v/v.
\]
This follows by differentiating $\log v+\beta\log\te$. Let $\ell_Q$ denote the profit-weighted mean of $\ell(y)$ among entrepreneurs.

Integrating $\max\{y,\tw,u\}$ over all agents gives $L+Q+uR$. Ties have measure~zero. At each boundary the two relevant payoffs agree, so the boundary terms cancel when we differentiate. Subtracting $R\dot u$ from both sides gives
\begin{equation}\label{eq:riseenv}
 \dot L+\dot Q+u\dot R=Q(\ell_Q-P).
\end{equation}

\textbf{Flows across occupational boundaries.} Put $b=\min\{1,v\}$. At equilibrium $u<b$ since $L,Q>0$. At alignment these inequalities also require $u<d<1$. For $\tau>0$ let $k$ and $n$ be the masses per unit change in the log transfer threshold on the employee and entrepreneur sides, respectively. Their independent components are
\[
 k_i=(1-\rho)a u^a(u/v)^{a/\beta},\qquad n_i=k_i/\beta .
\]
The diagonal contributes $k_d=\rho a u^a$ to $k$ if $u<d$ and $n_d=\rho(a/\beta)(u/v)^{a/\beta}$ to $n$ if $u>d$. These expressions follow by differentiating the recipient mass on each component, since on the diagonal recipients satisfy $\theta<\min\{u,(u/v)^{1/\beta}\}$. At zero tax take $k=n=0$.

For switches between entrepreneurship and wage work, define a positive measure $M$ on $[u,b]$. Its independent part is
\[
 dM_i(y)=(1-\rho)\frac{a^2}{\beta}y^{a-1}(y/v)^{a/\beta}\,dy.
\]
Indeed, at worker ability $y$, the cutoff in entrepreneurial ability is $(y/v)^{1/\beta}$. A unit increase in log profit shifts the log cutoff by $-1/\beta$. When $u<d<1$, add the diagonal atom of mass $M_d=\rho a d^a/(\beta-1)$ at $d$, since $\dot d/d=(P-\ell(d))/(\beta-1)$. There is no diagonal atom when $u>d$ or $d>1$.

At each change of configuration, we take the limits of the diagonal terms separately from each side. At $u=d$, the formula from $u<d<1$ retains $k_d$ and $M_d$, while the formula from $u>d$ retains only $n_d=\rho a u^a/\beta$. Although the diagonal employee interval has zero length at the boundary, its mass $\rho(d^a-u^a)$ can have a nonzero derivative on the side where it opens. At $d=1$, only the formula from $d<1$ retains $M_d$. Both sides retain $k_d$ if $\tau>0$, while $k=n=0$ on both sides if $\tau=0$.

Write $M_0=\int dM>0$, $\bar y=\int y\,dM/M_0$ and $\ell_M=\int\ell(y)\,dM/M_0$. Then
\begin{align}
 \dot W &= M_0(P-\ell_M)-kC, \label{eq:risew}\\
 \dot L &= \int y(P-\ell(y))\,dM-ukC, \label{eq:risel}\\
 \dot R &= (k+n)C+nP. \label{eq:riser}
\end{align}
For example, at the profit-transfer boundary, log profits change by $-P$, so the flow into transfers there is $n(C+P)$. Since $y$ and $\ell(y)$ are increasing, their covariance under $M/M_0$ is nonnegative. Therefore
\begin{equation}\label{eq:risecov}
 \dot L\leq \bar y\,\dot W+k(\bar y-u)C .
\end{equation}

\textbf{Regularity and signs.} For $\tau>0$ put $h=(1-\tau)R$. Combining the differentiated budget with \eqref{eq:riseenv} and $L=\omega Q$ gives
\begin{align}
 C+\dot R/h&=\lambda(\ell_Q-P), \label{eq:risec}\\
 \dot L/L&=\lambda\nu+C+\dot R/R
 =\lambda\nu+\tau C+(1-\tau)\lambda(\ell_Q-P). \label{eq:risebal}
\end{align}
In particular,
\[
 (h+k+n)C=h\lambda\ell_Q-(n+h\lambda)P .
\]
This equation makes $C$ strictly decreasing in $P$. A second equation follows by equating the expressions for $\dot L$ in \eqref{eq:risel} and \eqref{eq:risebal}. After substitution, the expression for $\dot L$ in \eqref{eq:risel} increases strictly in $P$, whereas that in \eqref{eq:risebal} decreases strictly. Thus the linear system is nonsingular. At $P=0$ the former is nonpositive and the latter positive since $\ell_Q\geq0$. Thus $P>0$. At zero tax use $\dot L/L=\lambda(\nu+\ell_Q-P)$ directly with \eqref{eq:risel}, again with a nonzero coefficient on $P$. Here the signs below do not require $P>0$.

For $\tau>0$, $C$ is the derivative of $\log u$, and $P=\ell(d)+(\beta-1)\dot d/d$ is an invertible affine function of the derivative of $\log d$. Thus the system is equivalent to the equilibrium equations linearized in the log cutoffs. At zero tax $u$ is fixed and only the entry equation is needed. The implicit function theorem applies within each configuration.

\textbf{Changes in cutoff configuration.} Since $u<\min\{1,v\}$, the only possible changes occur at $u=d$ or $d=1$. They cannot occur simultaneously. At either boundary, extend the formulas from either side by continuing the integration limits and allowing signed intervals. Each extension is continuously differentiable. The same nonsingularity argument applies to each extension with its own limiting coefficients.

Apply the implicit function theorem to each extension. This gives two local $C^1$ branches for $(d,u,W,R)$ through the equilibrium. By Proposition~\ref{prop:equilibrium}, the equilibrium is a continuous selection from these branches. If their derivatives differ, the branches are disjoint on a sufficiently small open interval to the right, so the equilibrium must stay on one branch there. If their derivatives agree, the branches have the same first-order expansion. Either way, the equilibrium vector has a right derivative. The bounds below apply to both sets of limiting coefficients.

\textbf{Two bounds.} First, for $\tau>0$,
\begin{equation}\label{eq:risek}
 k(\bar y-u)\leq (1+k/R)L .
\end{equation}
To see this, the independent contribution $L_i$ integrates
$(1-\rho)a y^a\min\{1,(y/v)^{a/\beta}\}$ from $u$ to $1$. The integrand is at least $k_i$, so $k_i(\bar y-u)\leq L_i$. If $\rho>0$ and the diagonal adds $k_d=\rho a u^a$ to $k$, its labor supply $L_d$ is at least $k_d(\min\{d,1\}-u)$. Within a configuration, only $\bar y>d$ with $u<d<1$ can require an additional term. In this case $k=aR$ and
\[
 k_d(\bar y-d)\leq \frac{k_d}{M_d}\int y\,dM_i
 \leq(\beta-1)\frac{a}{\beta}L_i\leq a L_i .
\]
Indeed, $\bar y-d=\int(y-d)\,dM_i/M_0$, $k_d/M_d=(\beta-1)(u/d)^a$, and $\int y\,dM_i\leq(a/\beta)L_i$. Adding the independent and diagonal bounds gives $k(\bar y-u)\leq L+aL_i\leq(1+k/R)L$ in this case. This proves \eqref{eq:risek}, with the same bounds by limits from each side.

Second, changing variables from $\te$ to $y$ gives $Q=\int_u^v f(y)\,dy$ with
\[
 f(y)=\frac{a}{\beta}(y/v)^{a/\beta}
 \left[(1-\rho)\min\{1,y^a\}+\rho\,\mathbf 1\{y>d\}\right],\qquad u<y\leq v.
\]
Conditional on $y$, the bracketed expression is the probability that entrepreneurial earnings exceed wage earnings, up to ties. This density of profit is nondecreasing. We set $f(u)=n$ for the continuation under consideration and allow for an upward jump at $u$ when integrating by parts. Thus
\begin{equation}\label{eq:riselog}
 \int_u^v \log(b/y) f(y)\,dy +un\log(b/u) \leq Q ,
\end{equation}
where the second term is interpreted as zero when $u=0$. To verify this, discard the nonpositive integral above $b$ and integrate by parts on $[u,b]$ using the primitive $y[1+\log(b/y)]$. Equivalently, the difference between $\int_u^b f$ and the left side restricted to $[u,b]$ is $\int_{[u,b]} y\log(b/y)\,df(y)\geq0$, where the integral includes any jump from $n$ to $f(u+)$.

\textbf{Population employment.} Suppose $\dot W\leq0$. If $C>0$, \eqref{eq:risecov} and \eqref{eq:risek} yield $\dot L/L\leq(1+k/R)C$. But \eqref{eq:riser} and \eqref{eq:risebal} give $\dot L/L\geq\lambda\nu+(1+k/R)C$, a contradiction.

If $C\leq0$, \eqref{eq:risecov} gives $\dot L\leq0$, and \eqref{eq:risew} gives $P\leq\ell_M$. In fact, $\ell_M<\ell(b)$ because for $\rho<1$ the independent part of $M$ puts positive mass below $b$, while at alignment the diagonal atom lies at $d<1=b$. Also $\dot R\leq nP$. Using \eqref{eq:riseenv} and \eqref{eq:riselog}, we obtain
\[
 \dot Q\geq Q(\ell_Q-P)-unP>Q(\ell_Q-\ell(b))-un\ell(b)\geq -Q.
\]
The strict inequality follows from $P<\ell(b)$ and $Q+un>0$. Thus $\nu=\dot L/L-\dot Q/Q<1$, a contradiction. This includes zero tax.

\textbf{Workforce composition.} Since $s=W/(1-R)$, the result follows immediately if $\dot R\geq0$. Otherwise write $r_0=-\dot R/R>0$. By \eqref{eq:riser} and $P>0$, $C=-\delta<0$. Equation \eqref{eq:risec} gives
\[
 \delta+\frac{r_0}{1-\tau}=\lambda \Delta,\qquad \Delta=P-\ell_Q>0 .
\]
In particular $\delta<P$. Suppose $\dot s\leq0$. Then $\dot W\leq sRr_0\leq Rr_0=k\delta-n(P-\delta)$. By \eqref{eq:risew}, $P\leq\ell_M$. Equation \eqref{eq:risecov} gives $\dot L\leq\bar y Rr_0-k(\bar y-u)\delta\leq uRr_0$ because $Rr_0\leq k\delta$. Thus by \eqref{eq:risebal},
\[
 \nu\leq \Delta+\frac{uRr_0}{L}
 \leq \Delta\left(1+\frac{u}{\bar y-u}\right).
\]
For the first inequality, substitute $\delta+r_0=\lambda \Delta-\tau r_0/(1-\tau)$ into $\lambda\nu=\dot L/L+\delta+r_0$ and use $\tau/(1-\tau)=uR/(L+Q)$. For the second, $Rr_0\leq k\delta$ and $\delta+r_0\leq\lambda \Delta$ imply $(1+k/R)Rr_0\leq k\lambda \Delta$, so \eqref{eq:risek} applies.

Put $t=\log(\bar y/u)>0$. Jensen's inequality gives $P\leq\ell_M\leq t$. Since $f$ is nondecreasing on $[u,v]$ and $v\geq\bar y$, its mean of $\log(y/u)$ is at least the uniform mean on $[u,\bar y]$, namely $t-1+t/(e^t-1)$. Hence
\[
 \nu\leq\left(1-\frac{t}{e^t-1}\right)\left(1+\frac{1}{e^t-1}\right)<1 ,
\]
where the strict inequality follows from $t>1-e^{-t}$. This contradiction proves $\dot s>0$. Since $\beta'>0$, both signs carry over to derivatives with respect to $\alpha$. $\qed$
\par\endgroup

\subsection{The selection gap in closed form}\label{app:selgap}

At an equilibrium with cutoffs $(\tebar,\twbar)$ and elasticity $\beta$, the conditional means in \eqref{eq:selgap} follow from three closed-form pieces under $F(\theta)=\theta^a$. The population mean of $\tw$ is $a/(a+1)$ and its variance $a/(a+2) - [a/(a+1)]^2$. Employees supply $L$, so $\E[\tw\mathbf{1}_{\mW}] = L$. For recipients, let $c=g^{-1}(\twbar)$. On the diagonal the recipient interval ends at $\min\{c,\twbar\}$, while independent draws must satisfy both $\te<c$ and $\tw<\twbar$. Thus
\[
 \E[\tw\mathbf{1}_{\mR}]=\frac{a}{a+1}
 \left[\rho\min\{c,\twbar\}^{a+1}+(1-\rho)c^a\twbar^{\,a+1}\right].
\]
Then $\E[\tw\mathbf{1}_{\mE}] = a/(a+1) - L - \E[\tw\mathbf{1}_{\mR}]$ and the conditional means follow by dividing each group's total worker ability by its mass. With eight million draws at each of $\alpha=\alpha_S$ and $\alpha=0.5$, the simulated gaps differ from their analytical values by less than $0.003$ standard deviations.

\subsection{Proof of Proposition \ref{prop:postlabor}, Theorem \ref{thm:invariance}, and Proposition \ref{prop:wagefloor}}

\textbf{The transfer threshold.} For $0<\tau<1$ and $\alpha<1$, abbreviate $c=c(\alpha)$, $d=\tebar$ and $u=\twbar$. Since $c^\beta=d^{\beta-1}u$, eliminating $L$ from \eqref{eq:E1} and \eqref{eq:E2} yields
\[
 (1-\tau)(1-\eta)c^\beta\mu_R=\tau A S.
\]
Both recipients and entrepreneurs have positive mass, so $0<c<1$. All recipients have $\te\leq c$ and all entrepreneurs have $\te\geq c$. The only discrepancies from the allocation defined by this threshold alone are employees. Thus
\[
 0\leq c^a-\mu_R\leq\mu_W,\qquad
 0\leq\frac{a(1-c^{a+\beta})}{a+\beta}-S\leq\mu_W.
\]
By the positive-tax bound in the proof of Proposition~\ref{prop:collapse}, $\mu_W\to0$. For any subsequence with $c\to c_*$, the identity above and $A\to1-\bar\eta$ imply
\[
 (1-\tau)(a+\bbar)c_*^{a+\bbar}=\tau a(1-c_*^{a+\bbar}).
\]
The unique solution is $c_*=\cinf=X^{1/(a+\bbar)}\in(0,1)$. This proves convergence of $c$, the occupational shares and $S$, with $S_\infty=a(1-X)/(a+\bbar)$.

\textbf{The last employees.} When $\rho<1$, specialists with $\te<c$ and $\tw>u$ work as employees. Hence $\mu_W\geq(1-\rho)c^a(1-u^a)$. Since $\cinf>0$, this implies $u\to1$. When $\rho=1$, \eqref{eq:pole1} gives $u/d\to1$, hence $c/d=(u/d)^{1/\beta}\to1$. Thus both $u$ and $d$ tend to $\cinf$ in the aligned case. For $\rho<1$, $d=(c^\beta/u)^{1/(\beta-1)}$ gives the other limit in Proposition~\ref{prop:postlabor}.

\textbf{Output, transfers and wages.} Write $u_\infty=\lim_{\alpha\to1}u$. From \eqref{eq:E2},
\[
 \frac{L}{e_\ell}=\frac{(1-\tau)u\mu_R}{\tau A}
 \longrightarrow\frac{(1-\tau)u_\infty\mu_{R,\infty}}{\tau(1-\bar\eta)}\in(0,\infty).
\]
Consequently $e_\ell\sigma\log L\to0$ and $L^{e_\ell\sigma}\to1$. Equation \eqref{eq:aggY} gives $Y_\infty^{\bbar}=S_\infty=a(1-\tau)/(a+\bbar-\tau\bbar)$. The budget and \eqref{eq:cutoffs} give $T_\infty$ in Proposition~\ref{prop:postlabor} and $w_\infty=T_\infty/[(1-\tau)u_\infty]$, proving \eqref{eq:wfloor_lt1} and \eqref{eq:wfloor_eq1}.

\textbf{Invariance.} At $\alpha=1$, production uses no labor. Entry compares $(1-\tau)(1-\bar\eta)Y^{1-\bbar}\te^{\bbar}$ with $T$. For any joint distribution with the same entrepreneurial marginal, the terminal threshold therefore solves the same equation as $c_*$ above. This gives the same output, occupation shares and transfer for each tax rate and hence the same fiscal frontier. The limiting wage is a property of the approach to this allocation.

\textbf{Zero tax.} At $\tau=0$ the transfer is zero. By the proof of Proposition~\ref{prop:collapse}, $d\to0$, $\mu_E\to1$, and $S\to a/(a+\bbar)>0$. Eventually $d<1$, so \eqref{eq:E1} implies $L=e_\ell S/[(1-\eta)d^{\beta-1}]\geq e_\ell S$. Since $L\leq1$, we have $e_\ell\sigma\log L\to0$. Thus $Y_\infty^{\bbar}=a/(a+\bbar)$ by \eqref{eq:aggY}, and $w=(1-\eta)Yd^{\beta-1}/S\to0$. $\qed$

\subsection{Proof of Corollary \ref{cor:composition}}

$X(\tau) = \tau a/(a+\bbar-\tau\bbar)$ has $X'(\tau) = a(a+\bbar)/(a+\bbar-\tau\bbar)^2 > 0$, with $X(0^+) = 0$ and $X(1^-) = 1$. Hence $\mu_{R,\infty} = X^{a/(a+\bbar)}$ is continuous, strictly increasing, and spans $(0,1)$. $\qed$

\subsection{Proof of Proposition \ref{prop:frontier}}

Write $\mathrm{Rev}(\tau) \propto \tau\,Y_\infty(\tau)$ with $Y_\infty^{\bbar} = a(1-\tau)/(a+\bbar-\tau\bbar)$. The first-order condition $d\ln\mathrm{Rev}/d\tau = 0$ reads
\[
\frac{1}{\tau} \;-\; \frac{1}{\bbar(1-\tau)} \;+\; \frac{1}{a+\bbar-\tau\bbar} \;=\; 0,
\]
whose numerator over the common denominator is the quadratic whose smaller root appears in \eqref{eq:tauR}, $\bbar^2\tau^2 - (a\bbar+a+2\bbar^2)\tau + \bbar(a+\bbar) = 0$. Its value at $\tau = 0$ is $\bbar(a+\bbar) > 0$ and at $\tau = 1$ is $-a < 0$, so exactly one root lies in $(0,1)$, the smaller root displayed. For the transfer, $\ln T_\infty = \ln\mathrm{Rev} - \ln\mu_{R,\infty}$ with $\ln\mu_{R,\infty} = \frac{a}{a+\bbar}\big(\ln\tau + \ln a - \ln(a+\bbar-\tau\bbar)\big)$. The first-order condition reduces to $\bbar^2\tau^2 - (a+2\bbar^2)\tau + \bbar^2 = 0$, again positive at $\tau=0$ ($\bbar^2$) and negative at $\tau=1$ ($-a$), giving the smaller root \eqref{eq:tauT}.

\textbf{Ordering.} Since $T_\infty = \mathrm{Rev}/\mu_{R,\infty}$ and $\mu_{R,\infty}$ is strictly increasing in $\tau$ (Corollary~\ref{cor:composition}), at the transfer maximizer $d\ln\mathrm{Rev}/d\tau = d\ln\mu_{R,\infty}/d\tau > 0$. Revenue is still rising there, so $\tau^*_T < \tau^*_R$.

\textbf{Monotonicity in $\bbar$.} For the transfer quadratic, dividing by $\bbar^2$ gives the equivalent form $\tau + 1/\tau = 2 + a/\bbar^2$. The left side is strictly decreasing on $(0,1)$, and the right side is strictly decreasing in $\bbar$ and increasing in $a$, so $\tau^*_T$ is strictly increasing in $\bbar$, strictly decreasing in $a$, and converges to $1$ as $\bbar \to \infty$. For the revenue quadratic $G(\tau,\bbar) = \bbar^2\tau^2 - (a\bbar+a+2\bbar^2)\tau + \bbar(a+\bbar)$, implicit differentiation gives $\partial G/\partial\bbar = 2\bbar\tau^2 - (a+4\bbar)\tau + a + 2\bbar = 2\bbar(1-\tau)^2 + a(1-\tau) > 0$ and $\partial G/\partial\tau = 2\bbar^2\tau - (a\bbar+a+2\bbar^2) < 0$ at the smaller root, which lies left of the vertex $(a\bbar+a+2\bbar^2)/(2\bbar^2) > 1$. Hence $d\tau^*_R/d\bbar = -G_{\bbar}/G_\tau > 0$.

\textbf{Reduction at $a = 1$.} Substituting $a = 1$ into \eqref{eq:tauR} gives $\tau^*_R = \big(2\bbar^2+\bbar+1 - \sqrt{5\bbar^2+2\bbar+1}\big)/(2\bbar^2)$ and into \eqref{eq:tauT} gives $\tau^*_T = \big(1+2\bbar^2-\sqrt{1+4\bbar^2}\big)/(2\bbar^2)$, which are the expressions for the uniform marginal. Direct numerical maximization of both objectives confirms the closed forms at the calibrated $(a,\bbar)$, and a grid over $\bbar$ confirms both monotonicity claims. $\qed$

\subsection{Proof of Lemma \ref{lem:attention}}

One unit of scale absorbs attention $\alpha\nu_k + (1-\alpha)\nu_\ell = \nu_\ell(1-\tilde c\alpha)$ and effective attention is $\bar\kappa(1+b\alpha)$, so the feasible span is \eqref{eq:gammaatt}. Differentiating the ratio, $\gamma_{\mathrm{att}}'(\alpha) = \gamma_0\,[\,b(1-\tilde c\alpha) + \tilde c(1+b\alpha)\,]/(1-\tilde c\alpha)^2 = \gamma_0(b+\tilde c)/(1-\tilde c\alpha)^2$, which is strictly positive when $b + \tilde c > 0$ and gives $\gamma_{\mathrm{att}}'(0) = \gamma_0(b+\tilde c)$. Differentiating once more, $\gamma_{\mathrm{att}}''(\alpha) = 2\tilde c\,\gamma_0(b+\tilde c)/(1-\tilde c\alpha)^3$, strictly positive if and only if $\tilde c > 0$. If $\tilde c = 0$ the denominator of \eqref{eq:gammaatt} is constant and $\gamma_{\mathrm{att}}(\alpha) = \gamma_0(1+b\alpha) = \gamma_0 + \gamma_0 b\,\alpha$ exactly. The endpoints follow by evaluation at $\alpha \in \{0,1\}$. $\qed$

\subsection{Proof of Proposition \ref{prop:locus}}

\emph{(i)} Fix $\zeta$, $\tau$, $a$, $\rho$ and an automation level. The derived objects are $\eta$, $\beta = \zeta/(1-\eta)$, $\sigma = 1/(1-\eta)$, $A = 1-\eta+e_\ell$, and $e_k = \eta - e_\ell$, all functions of $(e_\ell, \eta)$ alone. The profit function, the wage $w = e_\ell Y/L$, the occupational boundary $g$, the aggregation identity $Y^{\beta} = L^{e_\ell\sigma}S$, and the two equilibrium conditions \eqref{eq:E1} and \eqref{eq:E2} are built from these objects and the fixed distributional and policy parameters. Two specifications assigning the same $(e_\ell, \eta)$ therefore yield the same system, and the sets of solutions coincide.

\emph{(ii)} Under the pure-supervision form, $\eta = \zeta\gamma_0/(1-\tilde c\alpha)$, so $1-\tilde c\alpha = \zeta\gamma_0/\eta$ and $\alpha = (1 - \zeta\gamma_0/\eta)/\tilde c$. Substituting into $e_\ell = (1-\alpha)\eta$ gives
\[
e_\ell \;=\; \frac{\zeta\gamma_0 - (1-\tilde c)\,\eta}{\tilde c},
\]
affine and strictly decreasing in $\eta$. Under the task-scalability form, $\eta = \zeta[\gamma_\ell + (\gamma_k-\gamma_\ell)\alpha]$ gives $\alpha = (\eta - \zeta\gamma_\ell)/(\zeta(\gamma_k-\gamma_\ell))$ and
\[
e_\ell \;=\; \zeta(1-\alpha)\gamma_\ell \;=\; \frac{\gamma_\ell\,(\zeta\gamma_k - \eta)}{\gamma_k - \gamma_\ell},
\]
also affine and strictly decreasing. Both lines pass through $(\zeta\gamma_0, \zeta\gamma_0)$ at $\alpha=0$ and $(\bar\eta, 0)$ at $\alpha=1$ when the endpoints are matched, and a line through two points is unique, so the loci coincide. In each specification $\eta$ is continuous and strictly increasing in $\alpha$ (with derivative $\zeta\gamma_0\tilde c/(1-\tilde c\alpha)^2$ and $\zeta(\gamma_k-\gamma_\ell)$ respectively), hence a bijection onto $[\zeta\gamma_0, \bar\eta]$. Composing one bijection with the inverse of the other gives the strictly increasing reparameterization $\alpha_t = (\eta_c(\alpha_c) - \zeta\gamma_0)/(\zeta(\gamma_k-\gamma_\ell))$ under which, by part (i), every equilibrium object agrees.

\emph{(iii)} Let $e_\ell = \mathcal L(\eta)$ be affine with slope $\mathcal L' < 0$ and $\mathcal L(\bar\eta) = 0$. Then $\omega(\eta) = \mathcal L(\eta)/(1-\eta)$ and
\[
\frac{d\omega}{d\eta} \;=\; \frac{N(\eta)}{(1-\eta)^2}, \qquad N(\eta) \;\equiv\; \mathcal L'(\eta)\,(1-\eta) + \mathcal L(\eta).
\]
Since $\mathcal L$ is affine, $N'(\eta) = -\mathcal L' + \mathcal L' = 0$. The numerator is constant, so $d\omega/d\eta$ has constant sign along the locus. Evaluating at $\bar\eta$, $N = \mathcal L'\,(1-\bar\eta)$, which is strictly negative when $\bar\eta < 1$ and zero exactly when $\bar\eta = 1$. Since $\eta$ is strictly increasing in $\alpha$, $\omega$ is strictly decreasing in $\alpha$ in the former case and constant before the endpoint in the latter. For the pure-supervision form, substitute $1-\eta = (1-\tilde c\alpha - \zeta\gamma_0)/(1-\tilde c\alpha)$ into $\omega = e_\ell/(1-\eta)$ to get the closed form $\omega(\alpha) = \zeta\gamma_0(1-\alpha)/\big((1-\zeta\gamma_0) - \tilde c\alpha\big)$. Its derivative has the sign of $\tilde c - (1-\zeta\gamma_0)$, and admissibility of the terminal economy, $\bar\eta = \zeta\gamma_0/(1-\tilde c) < 1$, is exactly $\tilde c < 1-\zeta\gamma_0$.

\emph{(iv)} From the display in (iii), $d\omega/d\eta > 0$ if and only if $\mathcal L'(\eta) > -\mathcal L(\eta)/(1-\eta) = -\omega$, for any differentiable locus. At $\alpha = 0$, $\mathcal L'(\eta_0) = e_\ell'(0)/\eta'(0) = [\gamma'(0) - \gamma_0]/\gamma'(0)$ for the common-span technology with $\gamma'(0)>0$, and the condition $[\gamma'(0)-\gamma_0]/\gamma'(0) > -\zeta\gamma_0/(1-\zeta\gamma_0)$ rearranges to $\gamma'(0) > \gamma_0(1-\zeta\gamma_0)$, matching Lemma~\ref{lem:omega}. For the common-span linear specification with $\gamma_1>0$, $\eta = \zeta(\gamma_0+\gamma_1\alpha)$ gives $\alpha = (\eta-\zeta\gamma_0)/(\zeta\gamma_1)$ and $e_\ell = (1-\alpha)\eta = \eta\big(1 - (\eta-\zeta\gamma_0)/(\zeta\gamma_1)\big)$, with $d^2 e_\ell/d\eta^2 = -2/(\zeta\gamma_1) < 0$. Thus the locus is strictly concave. Writing $u = (\eta - \zeta\gamma_0)/(\bar\eta - \zeta\gamma_0) \in [0,1]$ for locus progress, the concave locus is $e_\ell = \eta(1-u)$ and the affine locus with the same endpoints is $e_\ell = \zeta\gamma_0(1-u)$. Their difference $(\eta - \zeta\gamma_0)(1-u)$ is strictly positive for $u \in (0,1)$. $\qed$

\section{Foundations for the Timing of Span Gains}\label{sec:foundations}

The linear span in Lemma~\ref{lem:modular} rests on an assumption about timing. With fixed endpoints, a linear path delivers larger early gains than a strictly convex path. We first show how two ways of economizing on managerial attention produce different paths. We then ask whether occupational outcomes can distinguish them.

\subsection{An attention model with two automation margins}\label{sec:attention}

We assume that each additional unit of span, measured by the scale elasticity $\gamma$, requires a fixed amount of managerial attention at a given task mix. The supervision cost per unit of span is $\alpha\nu_k+(1-\alpha)\nu_\ell$, where $0<\nu_k\leq\nu_\ell$. Thus automated tasks require weakly less attention than tasks performed by employees. Automation may also help the entrepreneur coordinate and process information. Historical changes in accounting, communications, and management provide examples of how firms extended managerial reach \citep{Chandler1977}. We represent this second effect by an attention budget $\bar\kappa(1+b\alpha)$, with $b\geq0$. Dividing the budget by the cost per unit gives the feasible span
\begin{equation}\label{eq:gammaatt}
\gamma_{\mathrm{att}}(\alpha) \;=\; \frac{\bar\kappa\,(1+b\,\alpha)}{\alpha\,\nu_k + (1-\alpha)\,\nu_\ell}
\;=\; \frac{\gamma_0\,(1 + b\,\alpha)}{\,1 - \tilde c\,\alpha\,},
\qquad \gamma_0 \equiv \frac{\bar\kappa}{\nu_\ell}, \quad \tilde c \equiv 1 - \frac{\nu_k}{\nu_\ell} \in [0,1).
\end{equation}

\begin{lemma}[The two-margin span]\label{lem:attention}
The span \eqref{eq:gammaatt} satisfies $\gamma_{\mathrm{att}}'(\alpha) = \gamma_0(b+\tilde c)/(1-\tilde c\alpha)^2$, so it is strictly increasing whenever $b + \tilde c > 0$, with initial slope $\gamma_{\mathrm{att}}'(0) = \gamma_0(b+\tilde c)$ and endpoints $\gamma_0$ and $\gamma_0(1+b)/(1-\tilde c)$. Differentiating again gives $\gamma_{\mathrm{att}}'' = 2\tilde c\,\gamma_0(b+\tilde c)/(1-\tilde c\alpha)^3$, so the span is strictly convex if $\tilde c > 0$ and exactly linear if $\tilde c = 0$, in which case $\gamma_{\mathrm{att}}(\alpha) = \gamma_0 + \gamma_1\alpha$ with $\gamma_1 = \gamma_0\,b$.
\end{lemma}

With supervision savings alone ($b=0$, $\tilde c>0$), the span is the reciprocal of an affine function and therefore strictly convex. With managerial augmentation alone ($\tilde c=0$), the span is linear. The distinction matters because the two mechanisms deliver gains at different stages of automation.

We assume that supervision costs are proportional to task shares and that effective attention increases linearly with automation. These assumptions specify the total span. Applying it to both inputs with weights $\alpha$ and $1-\alpha$ is a separate assumption. Appendices~\ref{sec:loading} and \ref{app:attention_variant} consider alternatives.

\subsection{Which technology paths yield the same outcomes?}\label{sec:locus}

For a given $\zeta$, two revenue elasticities summarize technology in the equilibrium conditions. The sum $\eta$ determines $\beta$ and $\sigma$. The labor elasticity $e_\ell$ then determines $e_k=\eta-e_\ell$ and $A=1-\eta+e_\ell$. We call the curve traced by $(\eta(\alpha),e_\ell(\alpha))$ the \emph{technology locus}. Each specification below starts at $(\zeta\gamma_0,\zeta\gamma_0)$ and ends at $(\bar\eta,0)$.

Suppose now that scalability differs by task. Automated tasks have elasticity $\gamma_k$ and manual tasks have elasticity $\gamma_\ell<\gamma_k$. This \emph{task-scalability} specification gives $e_k=\zeta\alpha\gamma_k$, $e_\ell=\zeta(1-\alpha)\gamma_\ell$, and $\eta=\zeta[\gamma_\ell+(\gamma_k-\gamma_\ell)\alpha]$. The sum is linear in $\alpha$, although the two inputs no longer share a common span.

\begin{proposition}[The technology locus]\label{prop:locus}
Fix $\zeta,\tau,a,\rho$ and impose Assumption~\ref{ass:parameters} on the endpoints. In parts (ii) through (iv) take $\eta$ strictly increasing along the path.
\begin{itemize}[itemsep=1pt]
\item[(i)] \emph{Sufficiency.} At a given pair $(e_\ell,\eta)$ the specifications considered here yield the same equilibrium conditions. If two specifications trace the same locus in the same order, they generate the same sequence of equilibrium outcomes up to a change in the timing of automation.
\item[(ii)] \emph{Equivalence.} With distinct matched endpoints ($\gamma_\ell = \gamma_0$, $\zeta\gamma_k = \bar\eta = \zeta\gamma_0/(1-\tilde c)$), the pure-supervision attention form ($b=0$ in \eqref{eq:gammaatt}, common span, strictly convex $\gamma$) and the task-scalability form (linear $\eta$, asymmetric loading) trace the same affine locus, the straight line from $(\zeta\gamma_0, \zeta\gamma_0)$ to $(\bar\eta, 0)$. They are the same sequence of economies up to a strictly increasing reparameterization of $\alpha$.
\item[(iii)] \emph{Labor demand on the affine locus.} Along any affine locus that reaches $e_\ell = 0$ at $\bar\eta < 1$, the labor demand index $\omega = e_\ell/(1-\eta)$ is strictly decreasing along the entire path. The sign of $d\omega/d\eta$ is constant on an affine locus, and it is negative whenever $\bar\eta < 1$. At the excluded boundary $\bar\eta=1$, $\omega$ would be constant for $\alpha<1$. Under the pure-supervision form this specializes to the closed form $\omega(\alpha) = \zeta\gamma_0(1-\alpha)/\big((1-\zeta\gamma_0) - \tilde c\,\alpha\big)$, strictly decreasing for every admissible $\tilde c$, with the knife edge at $\tilde c = 1-\zeta\gamma_0$.
\item[(iv)] \emph{The slope of the labor demand index.} On a differentiable locus $e_\ell=\mathcal L(\eta)$ with $\eta'(\alpha)>0$, we have $\omega'(\alpha)>0$ exactly when $\mathcal L'(\eta)>-\omega$. At zero in a common-span model with $\gamma'(0)>0$, this is equivalent to $\gamma'(0)>\gamma_0(1-\zeta\gamma_0)$. When $\gamma_1>0$, the linear common span traces the strictly concave locus $e_\ell=\eta\big(1-(\eta-\zeta\gamma_0)/(\zeta\gamma_1)\big)$, strictly above the affine locus between their common endpoints.
\end{itemize}
\end{proposition}

The pure-supervision and task-scalability specifications give identical outcomes at matched values of $\eta$. Both imply a falling labor demand index. Employment may still rise because profit becomes more sensitive to ability, as Proposition~\ref{prop:rise} shows directly for the aligned economy. At the calibrated parameters, the linear common span initially raises both the wage share and the labor demand index.

\subsection{Factor loading}\label{sec:loading}

In the baseline, a larger span raises both input elasticities at a given task mix. If instead the gains apply only to automated tasks, then $e_k=\zeta\alpha\gamma(\alpha)$ and $e_\ell=\zeta(1-\alpha)\gamma_0$. Appendix~\ref{app:attention_variant} shows that the resulting locus lies below the affine one at every interior value of $\eta$.
\subsection{The shape of the span path}\label{ssec:spanshape}

\begin{figure}[t]
\centering
\includegraphics[width=0.98\textwidth]{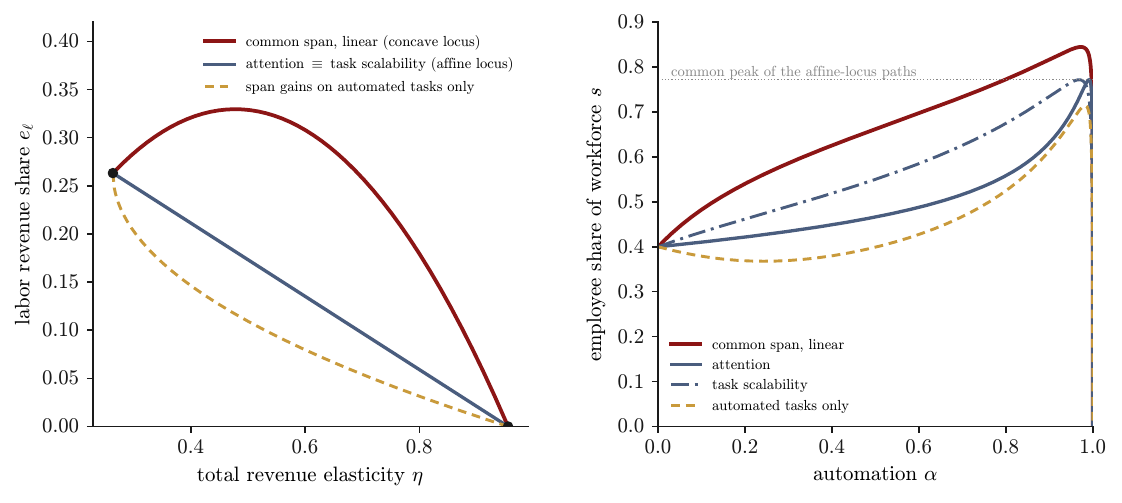}
\caption{Technology and workforce composition at the baseline parameters. The left panel shows three loci with common endpoints. A linear common span gives the upper curve. Pure supervision savings and task scalability give the same straight line. Gains confined to automated tasks give the lower curve. The right panel plots $s$ against $\alpha$. The dotted horizontal line marks the common peak height of the two paths with an affine locus.}
\label{fig:spanpaths}
\end{figure}

We first hold the calibrated parameters and the span endpoints $\gamma(0)=\CalGammaZero$ and $\gamma(1)=0.995$ fixed. Figure~\ref{fig:spanpaths} and Table~\ref{tab:spanpaths} compare the linear common span, pure supervision savings, task scalability, and gains confined to automated tasks. The four economies have the same initial employee share $s(0)=\ShareZ$ and the same terminal allocation.

In both specifications with an affine locus, $\mu_W$ and $s$ rise initially even though the wage share and $\omega$ are falling. This illustrates that the condition in Theorem~\ref{thm:riseall} is sufficient but not necessary for an initial rise. The two specifications yield the same peak values of $\mu_W$ and $s$, as Proposition~\ref{prop:locus}(ii) implies. The composition peak occurs at $\alpha_S=\SpanAttAlphaS$ under pure supervision savings and $\alpha_S=\SpanTaskAlphaS$ under task scalability. At that peak, $s=\SpanAttSMax$, participation is $\SpanAttWf$, and the selection gap is $+\SpanAttSelgap$, compared with $\SMax$, $0.620$, and $+0.20$ in the baseline.

\begin{table}[t]
\centering\small
\caption{Endpoint-matched span paths and the peaks}
\label{tab:spanpaths}
\begin{tabular}{lccccc}
\toprule
Specification & $\omega$ path & $\mu_W(0)$ & $\max \mu_W$ (at $\alpha$) & $s$ at $\mu_W$ peak & $\max s$ (at $\alpha$) \\
\midrule
Linear common span & rise, fall & $\SpanLinMuWZero$ & $\SpanLinMuWPk$ ($\SpanLinAlphaP$) & $\SpanLinSAtP$ & $\SpanLinSMax$ ($\SpanLinAlphaS$) \\
Attention (supervision) & falling & $\SpanAttMuWZero$ & $\SpanAttMuWPk$ ($\SpanAttAlphaP$) & $\SpanAttSAtP$ & $\SpanAttSMax$ ($\SpanAttAlphaS$) \\
Task scalability & falling & $\SpanTaskMuWZero$ & $\SpanTaskMuWPk$ ($\SpanTaskAlphaP$) & $\SpanTaskSAtP$ & $\SpanTaskSMax$ ($\SpanTaskAlphaS$) \\
Automated-tasks-only & falling & $\SpanBiasMuWZero$ & $\SpanBiasMuWPk$ ($\SpanBiasAlphaP$) & $\SpanBiasSAtP$ & $\SpanBiasSMax$ ($\SpanBiasAlphaS$) \\
\bottomrule
\end{tabular}
\parbox{0.97\textwidth}{\footnotesize \vspace{2pt} All rows use the baseline parameters and matched span endpoints. The second and third rows trace the same affine locus at different speeds. Parentheses report the value of $\alpha$ at each maximum.}
\end{table}

We next recalibrate the economy with pure supervision savings, holding $\gamma(1)=0.995$ fixed. At $(\hat\gamma_0,\hat\tau,\hat a,\hat\rho)=(\RecalGammaZero,\,\RecalTau,\,\RecalA,\,\RecalRho)$, this specification matches all four targets with $\alpha_S=\RecalAlphaS$. The fitted tax rate is about one-tenth of its baseline value. The four calibration targets alone cannot distinguish the two loci. Observations on the wage share could help because its initial slope has opposite signs in the two calibrated economies.

\section{Calibration Details}\label{app:calibration}

\begin{table}[H]
\centering
\caption{Local responses of calibration moments, $\partial m/\partial \ln p$ at the calibrated point}
\label{tab:jacobian}
\begin{tabular}{lcccc}
\toprule
Moment & $\gamma_0$ & $\tau$ & $a$ & $\rho$ \\
\midrule
Peak employee share $\max_\alpha s$ & $+0.017$ & $-0.019$ & $-0.064$ & $+0.022$ \\
Initial share $s(0)$ & $+0.495$ & $-0.035$ & $-0.067$ & $+0.106$ \\
Selection gap $\Delta$ & $+0.014$ & $-0.163$ & $-0.030$ & $+1.118$ \\
Participation $\mu_W + \mu_E$ at peak & $+0.024$ & $-0.097$ & $+0.208$ & $+0.003$ \\
\bottomrule
\end{tabular}
\parbox{0.9\textwidth}{\footnotesize \vspace{2pt} We use central finite differences. The entries are changes in each moment per unit change in the log parameter. The absolute response of the selection gap to $\ln\rho$ is about seven times the next largest entry in that row.}
\end{table}

\begin{table}[!t]
\centering\small
\setlength{\tabcolsep}{4pt}
\caption{Recalibrations under alternative fixed parameters and targets}
\label{tab:sensitivity}
\begin{tabular}{lcccccc}
\toprule
Case & $\gamma_0$ & $\tau$ & $a$ & $\rho$ & $\alpha_S$ & fit \\
\midrule
Baseline ($\varepsilon{=}25$, $\gamma(1){=}0.995$, $\Delta{=}0.20$) & $0.274$ & $0.044$ & $0.371$ & $0.446$ & $0.972$ & exact \\
$\varepsilon=10$, $\tau\geq0.001$ & $0.247$ & $0.001$ & $0.127$ & $0.362$ & $0.963$ & peak $0.832$ \\
$\varepsilon=10$, $\tau\geq0.0001$ & $0.234$ & $0.000224$ & $0.104$ & $0.345$ & $0.969$ & exact \\
$\gamma(1) = 0.98$ & $0.254$ & $0.020$ & $0.266$ & $0.410$ & $0.969$ & exact \\
Selection target $\Delta = 0.10$ & $0.278$ & $0.042$ & $0.364$ & $0.403$ & $0.973$ & exact \\
Selection target $\Delta = 0.40$ & $0.264$ & $0.047$ & $0.383$ & $0.529$ & $0.971$ & exact \\
\bottomrule
\end{tabular}
\parbox{0.94\textwidth}{\footnotesize \vspace{2pt} Each row minimizes the sum of squared deviations from the four targets. Reported parameters are rounded. At $\varepsilon=10$ the first fit reaches the numerical tax floor of $0.001$ and yields moments $(0.8320,0.4003,0.2005,0.6183)$ in the order of Table~\ref{tab:jacobian}. The second fit relaxes only that floor.}
\end{table}

The tax floor is a numerical choice. The model permits $\tau=0$. Table~\ref{tab:sensitivity} shows why this distinction matters when interpreting sensitivity to demand elasticity. Across the rows of Table~\ref{tab:sensitivity} that fit exactly, $\hat\rho$ ranges from about $0.35$ to $0.53$ and $\alpha_S$ remains close to $0.97$.

\section{Span Gains Confined to Automated Tasks}\label{app:attention_variant}

Suppose that gains in span apply only to automated tasks. The elasticities are then
\[
e_k = \zeta\,\alpha\,\gamma(\alpha), \qquad e_\ell = \zeta\,(1-\alpha)\,\gamma_0, \qquad
\eta = \zeta\big(\gamma_0 + \gamma_1\alpha^2\big).
\]
For $\gamma_1>0$, write $u=(\eta-\zeta\gamma_0)/(\zeta\gamma_1)=\alpha^2$. The resulting locus $e_\ell=\zeta\gamma_0(1-\sqrt{u})$ lies strictly below the affine locus $\zeta\gamma_0(1-u)$ at each $0<u<1$. Both yield the same terminal allocation as the baseline because $\eta(1)=\zeta(\gamma_0+\gamma_1)$ and $e_\ell(1)=0$.

The derivative of $\omega$ has the sign of $-(1-\zeta\gamma_0)+\zeta\gamma_1(2\alpha-\alpha^2)$, which is strictly negative by Assumption~\ref{ass:parameters}(iii). Since $\eta'(0)=0$, we have $\omega'(0)=-\omega(0)<0$ and $\beta'(0)=0$. The partial derivatives in Proposition~\ref{prop:rise}(i) therefore imply that $\mu_W$ initially declines under alignment. We also find an initial decline numerically at the calibrated correlation.

In the calibration, the population employee share subsequently rises to $\SpanBiasMuWPk$ at $\alpha=\SpanBiasAlphaP$, compared with $\SpanLinMuWPk$ at $\alpha=\SpanLinAlphaP$ in the baseline. Because it falls initially, this path does not satisfy Definition~\ref{def:bubble}. Across the three loci in Figure~\ref{fig:spanpaths}, the maximum employee share of the workforce is highest under the linear common span ($\SpanLinSMax$), intermediate on the affine locus ($\SpanAttSMax$), and lowest when only automated tasks benefit ($\SpanBiasSMax$). This ranking is numerical.

\bibliographystyle{plainnat}
\bibliography{references}

\begin{thebibliography}{36}
\providecommand{\natexlab}[1]{#1}
\providecommand{\url}[1]{\texttt{#1}}
\expandafter\ifx\csname urlstyle\endcsname\relax
  \providecommand{\doi}[1]{doi: #1}\else
  \providecommand{\doi}{doi: \begingroup \urlstyle{rm}\Url}\fi

\bibitem[Acemoglu and Autor(2011)]{AcemogluAutor2011}
Daron Acemoglu and David Autor.
\newblock Skills, tasks and technologies: Implications for employment and
  earnings.
\newblock In Orley Ashenfelter and David Card, editors, \emph{Handbook of Labor
  Economics}, volume~4B, pages \bibrange{1043,1171}. Elsevier, 2011.

\bibitem[Acemoglu and Restrepo(2018)]{AcemogluRestrepo2018}
Daron Acemoglu and Pascual Restrepo.
\newblock The race between man and machine: Implications of technology for
  growth, factor shares, and employment.
\newblock \emph{American Economic Review}, 108\penalty0 (6):\penalty0
  \bibrange{1488,1542}, 2018.

\bibitem[Acemoglu and Restrepo(2019)]{AcemogluRestrepo2019}
Daron Acemoglu and Pascual Restrepo.
\newblock Automation and new tasks: How technology displaces and reinstates
  labor.
\newblock \emph{Journal of Economic Perspectives}, 33\penalty0 (2):\penalty0
  \bibrange{3,30}, 2019.

\bibitem[Aghion et~al.(2019)Aghion, Jones, and Jones]{AghionJonesJones2019}
Philippe Aghion, Benjamin~F. Jones, and Charles~I. Jones.
\newblock Artificial intelligence and economic growth.
\newblock In Ajay Agrawal, Joshua Gans, and Avi Goldfarb, editors, \emph{The
  Economics of Artificial Intelligence: An Agenda}, pages \bibrange{237,282}.
  University of Chicago Press, 2019.

\bibitem[Autor and Thompson(2025)]{AutorThompson2025}
David Autor and Neil Thompson.
\newblock Expertise.
\newblock \emph{Journal of the European Economic Association}, 23\penalty0
  (4):\penalty0 \bibrange{1203,1271}, 2025.

\bibitem[Autor et~al.(2024)Autor, Chin, Salomons, and
  Seegmiller]{AutorChinSalomonsSeegmiller2024}
David Autor, Caroline Chin, Anna Salomons, and Bryan Seegmiller.
\newblock New frontiers: The origins and content of new work, 1940-2018.
\newblock \emph{Quarterly Journal of Economics}, 139\penalty0 (3):\penalty0
  \bibrange{1399,1465}, 2024.

\bibitem[Autor(2015)]{Autor2015}
David~H. Autor.
\newblock Why are there still so many jobs? {T}he history and future of
  workplace automation.
\newblock \emph{Journal of Economic Perspectives}, 29\penalty0 (3):\penalty0
  \bibrange{3,30}, 2015.

\bibitem[Bessen(2019)]{Bessen2019}
James Bessen.
\newblock Artificial intelligence and jobs: The role of demand.
\newblock In Ajay Agrawal, Joshua Gans, and Avi Goldfarb, editors, \emph{The
  Economics of Artificial Intelligence: An Agenda}, pages \bibrange{291,308}.
  University of Chicago Press, 2019.

\bibitem[Chandler(1977)]{Chandler1977}
Alfred~D. Chandler, Jr.
\newblock \emph{The Visible Hand: The Managerial Revolution in American
  Business}.
\newblock Belknap Press of Harvard University Press, Cambridge, MA, 1977.

\bibitem[Costinot and Werning(2023)]{CostinotWerning2023}
Arnaud Costinot and Iv\'{a}n Werning.
\newblock Robots, trade, and {L}uddism: A sufficient statistic approach to
  optimal technology regulation.
\newblock \emph{Review of Economic Studies}, 90\penalty0 (5):\penalty0
  \bibrange{2261,2291}, 2023.

\bibitem[Dixit and Stiglitz(1977)]{DixitStiglitz1977}
Avinash~K. Dixit and Joseph~E. Stiglitz.
\newblock Monopolistic competition and optimum product diversity.
\newblock \emph{American Economic Review}, 67\penalty0 (3):\penalty0
  \bibrange{297,308}, 1977.

\bibitem[Garicano(2000)]{Garicano2000}
Luis Garicano.
\newblock Hierarchies and the organization of knowledge in production.
\newblock \emph{Journal of Political Economy}, 108\penalty0 (5):\penalty0
  \bibrange{874,904}, 2000.

\bibitem[Garicano and Rossi-Hansberg(2006)]{GaricanoRossiHansberg2006}
Luis Garicano and Esteban Rossi-Hansberg.
\newblock Organization and inequality in a knowledge economy.
\newblock \emph{Quarterly Journal of Economics}, 121\penalty0 (4):\penalty0
  \bibrange{1383,1435}, 2006.

\bibitem[Gennaioli et~al.(2013)Gennaioli, La~Porta, {Lopez-de-Silanes}, and
  Shleifer]{Gennaioli2013}
Nicola Gennaioli, Rafael La~Porta, Florencio {Lopez-de-Silanes}, and Andrei
  Shleifer.
\newblock Human capital and regional development.
\newblock \emph{Quarterly Journal of Economics}, 128\penalty0 (1):\penalty0
  \bibrange{105,164}, 2013.

\bibitem[Gollin(2002)]{Gollin2002}
Douglas Gollin.
\newblock Getting income shares right.
\newblock \emph{Journal of Political Economy}, 110\penalty0 (2):\penalty0
  \bibrange{458,474}, 2002.

\bibitem[Gollin(2008)]{Gollin2008}
Douglas Gollin.
\newblock Nobody's business but my own: Self-employment and small enterprise in
  economic development.
\newblock \emph{Journal of Monetary Economics}, 55\penalty0 (2):\penalty0
  \bibrange{219,233}, 2008.

\bibitem[Guerreiro et~al.(2022)Guerreiro, Rebelo, and
  Teles]{GuerreiroRebeloTeles2022}
Jo{\~a}o Guerreiro, Sergio Rebelo, and Pedro Teles.
\newblock Should robots be taxed?
\newblock \emph{Review of Economic Studies}, 89\penalty0 (1):\penalty0
  \bibrange{279,311}, 2022.

\bibitem[Heckman and Honor\'{e}(1990)]{HeckmanHonore1990}
James~J. Heckman and Bo~E. Honor\'{e}.
\newblock The empirical content of the {Roy} model.
\newblock \emph{Econometrica}, 58\penalty0 (5):\penalty0 \bibrange{1121,1149},
  1990.

\bibitem[H{\'e}mous and Olsen(2022)]{HemousOlsen2022}
David H{\'e}mous and Morten Olsen.
\newblock The rise of the machines: Automation, horizontal innovation, and
  income inequality.
\newblock \emph{American Economic Journal: Macroeconomics}, 14\penalty0
  (1):\penalty0 \bibrange{179,223}, 2022.

\bibitem[Hipple and Hammond(2016)]{Hipple2016}
Steven~F. Hipple and Laurel~A. Hammond.
\newblock Self-employment in the {United States}.
\newblock U.S. Bureau of Labor Statistics, Spotlight on Statistics, 2016.

\bibitem[Hopenhayn(1992)]{Hopenhayn1992}
Hugo~A. Hopenhayn.
\newblock Entry, exit, and firm dynamics in long run equilibrium.
\newblock \emph{Econometrica}, 60\penalty0 (5):\penalty0 \bibrange{1127,1150},
  1992.

\bibitem[Hurst and Pugsley(2011)]{HurstPugsley2011}
Erik Hurst and Benjamin~Wild Pugsley.
\newblock What do small businesses do?
\newblock \emph{Brookings Papers on Economic Activity}, 42\penalty0
  (2):\penalty0 \bibrange{73,118}, 2011.

\bibitem[Ide and Talam{\`a}s(2025)]{IdeTalamas2025}
Enrique Ide and Eduard Talam{\`a}s.
\newblock Artificial intelligence in the knowledge economy.
\newblock \emph{Journal of Political Economy}, 133\penalty0 (12):\penalty0
  \bibrange{3762,3800}, 2025.

\bibitem[Jovanovic(1982)]{Jovanovic1982}
Boyan Jovanovic.
\newblock Selection and the evolution of industry.
\newblock \emph{Econometrica}, 50\penalty0 (3):\penalty0 \bibrange{649,670},
  1982.

\bibitem[Korinek and Stiglitz(2019)]{KorinekStiglitz2019}
Anton Korinek and Joseph~E. Stiglitz.
\newblock Artificial intelligence and its implications for income distribution
  and unemployment.
\newblock In Ajay Agrawal, Joshua Gans, and Avi Goldfarb, editors, \emph{The
  Economics of Artificial Intelligence: An Agenda}, pages \bibrange{349,390}.
  University of Chicago Press, 2019.

\bibitem[Lazear(2005)]{Lazear2005}
Edward~P. Lazear.
\newblock Entrepreneurship.
\newblock \emph{Journal of Labor Economics}, 23\penalty0 (4):\penalty0
  \bibrange{649,680}, 2005.

\bibitem[Lebergott(1964)]{Lebergott1964}
Stanley Lebergott.
\newblock \emph{Manpower in Economic Growth: The American Record since 1800}.
\newblock McGraw-Hill, New York, 1964.

\bibitem[Levine and Rubinstein(2017)]{LevineRubinstein2017}
Ross Levine and Yona Rubinstein.
\newblock Smart and illicit: Who becomes an entrepreneur and do they earn more?
\newblock \emph{Quarterly Journal of Economics}, 132\penalty0 (2):\penalty0
  \bibrange{963,1018}, 2017.

\bibitem[Lucas(1978)]{Lucas1978}
Robert~E. Lucas, Jr.
\newblock On the size distribution of business firms.
\newblock \emph{Bell Journal of Economics}, 9\penalty0 (2):\penalty0
  \bibrange{508,523}, 1978.

\bibitem[Moll et~al.(2022)Moll, Rachel, and Restrepo]{Moll2022}
Benjamin Moll, Lukasz Rachel, and Pascual Restrepo.
\newblock Uneven growth: Automation's impact on income and wealth inequality.
\newblock \emph{Econometrica}, 90\penalty0 (6):\penalty0 \bibrange{2645,2683},
  2022.

\bibitem[Nordhaus(2021)]{Nordhaus2021}
William~D. Nordhaus.
\newblock Are we approaching an economic singularity? {I}nformation technology
  and the future of economic growth.
\newblock \emph{American Economic Journal: Macroeconomics}, 13\penalty0
  (1):\penalty0 \bibrange{299,332}, 2021.

\bibitem[{OECD}(n.d.)]{OECDSelfEmployment}
{OECD}.
\newblock Self-employment rate.
\newblock Indicator definition.
  \url{https://www.oecd.org/en/data/indicators/self-employment-rate.html}, n.d.

\bibitem[Rosen(1982)]{Rosen1982}
Sherwin Rosen.
\newblock Authority, control, and the distribution of earnings.
\newblock \emph{Bell Journal of Economics}, 13\penalty0 (2):\penalty0
  \bibrange{311,323}, 1982.

\bibitem[Roy(1951)]{Roy1951}
Andrew~D. Roy.
\newblock Some thoughts on the distribution of earnings.
\newblock \emph{Oxford Economic Papers}, 3\penalty0 (2):\penalty0
  \bibrange{135,146}, 1951.

\bibitem[Thuemmel(2023)]{Thuemmel2023}
Uwe Thuemmel.
\newblock Optimal taxation of robots.
\newblock \emph{Journal of the European Economic Association}, 21\penalty0
  (3):\penalty0 \bibrange{1154,1190}, 2023.

\bibitem[Zeira(1998)]{Zeira1998}
Joseph Zeira.
\newblock Workers, machines, and economic growth.
\newblock \emph{Quarterly Journal of Economics}, 113\penalty0 (4):\penalty0
  \bibrange{1091,1117}, 1998.

\end{thebibliography}

\end{document}